\documentclass[final,5p,times,twocolumn]{elsarticle}
\usepackage[T1]{fontenc}
\usepackage{microtype}
\usepackage{amsmath,amssymb}
\usepackage{graphicx}
\usepackage{array}
\usepackage{placeins}
\usepackage[hidelinks]{hyperref}
\journal{Computer Physics Communications}
\makeatletter
\def\ps@pprintTitle{%
  \let\@oddhead\@empty
  \let\@evenhead\@empty
  \def\@oddfoot{%
    \hbox to \textwidth{\footnotesize\itshape
      Preprint submitted to \@journal\hfill\@date}%
  }%
  \let\@evenfoot\@oddfoot
}
\makeatother
\begin{document}
\begin{frontmatter}
\title{SALMONpy: A modular platform for light--matter simulations and AI-assisted research}
\author[qst]{Tomohito Otobe\corref{cor1}}
\ead{otobe.tomohito@qst.go.jp}
\author[qst]{Mizuki Tani}
\author[qst]{Shunsuke Yamada}
\author[hokudai]{Takeshi Iwasa}
\cortext[cor1]{Corresponding author.}
\address[qst]{Kansai Institute for Photon Science, National Institutes for Quantum Science and Technology,\\
Umemidai 8-1-7, Kizugawa, Kyoto, Japan 619-0215}
\address[hokudai]{Department of Chemistry, Faculty of Science, Hokkaido University, Sapporo 060-0810, Japan}
\begin{abstract}
The optical response of a complex structure can depend on quantum dynamics
localized in a small part of it. SALMONpy is a Python platform that
addresses this range of scales by assigning different material models to
regions of a common finite-difference time-domain (FDTD) domain. Dispersive
and nonlinear dielectric models can describe the optical surroundings,
while selected regions use real-time time-dependent density functional
theory (RT-TDDFT) with semilocal or hybrid functionals. Each TDDFT region
can use its own grid and Message Passing Interface (MPI) allocation, and
coupled simulations can resume on a different MPI layout.

Two applications illustrate this coupling. In a dispersive multilayer
cavity, the propagating electromagnetic field drives a local HSE06 silicon
response, whose current feeds back into FDTD. Near a gold ellipsoid,
spatially varying electric and magnetic fields drive acetylene, and the
induced molecular dipole acts back on the electromagnetic field. A live
connection to the all-electron code exciting demonstrates how the
platform can incorporate an external electronic solver.

The same modular design supports artificial intelligence (AI) assistants
in assembling simulations from existing modules. Machine-readable guidance
helps them propose observables, convergence checks and computational
settings for researchers to assess in light of their scientific goals.
SALMONpy records those decisions alongside audited inputs.
\end{abstract}
\end{frontmatter}
\section*{Program summary}
\noindent\textbf{Program title:} SALMONpy\\
\textbf{CPC Library link to program files:} To be assigned.\\
\textbf{Developer's repository link:}\\
\url{https://github.com/SALMON-TDDFT/SALMONpy}\\
\textbf{Public version:} \texttt{0.1.0a8} (commit
\href{https://github.com/SALMON-TDDFT/SALMONpy/tree/9c76b17493c22b7bff5bc6041ca90414a788ce4e}{\texttt{9c76b17}}).\\
\textbf{Installation:}
\href{https://github.com/SALMON-TDDFT/SALMONpy/blob/9c76b17493c22b7bff5bc6041ca90414a788ce4e/salmonpy/PACKAGING.md}{Build and installation guide}.\\
\textbf{Licensing provisions:} Apache License 2.0; third-party components retain
 their respective licenses.\\
\textbf{Programming language:} Python, Fortran and C.\\
\textbf{Operating systems:} Tested on Linux, macOS (Apple Silicon) and Windows.\\
\textbf{External routines/libraries:} NumPy; optional dependencies include SciPy,
Atomic Simulation Environment (ASE), phonopy, Libxc,
MolSSI Driver Interface (MDI) and MPI.\\[0.5em]
\textbf{Nature of problem:}
Simulating macroscopic optical phenomena in complex structures requires
models of microscopic quantum dynamics appropriate to the relevant physical
and computational scales.

\noindent\textbf{Solution method:}
Python couples the FDTD solver to independently configured dielectric and
quantum material models through hierarchical MPI groups. Molecular
TDDFT responds to spatially varying electromagnetic fields and returns source currents
to FDTD. Explicit interfaces enable external coupling and restart across
parallel layouts. ASE and phonopy
interfaces support structure preparation. A Skill, workflows, a machine-readable catalog
and a harness guide AI-assisted planning, execution and researcher review.

\noindent\textbf{Restrictions:}
Supported physical approximations and parallel layouts depend on the selected
module and interface. The bidirectional molecular coupling treats fixed ions and spinless
orbitals, including orbital magnetic coupling. Thermal
snapshots represent static lattice disorder.

\section{Introduction}
\label{sec:introduction}

Intense ultrashort light pulses drive matter far from equilibrium and
probe electronic motion on femtosecond and attosecond time scales~\cite{Krausz2009,Ghimire2019}.
Nanostructures and cavities control the amplitude, polarization and spatial
profile of electromagnetic fields (EM-fields)~\cite{Schuller2010,Ribeiro2018}.
Their interplay calls for simulations connecting macroscopic optics to
microscopic quantum dynamics. An explicit quantum-mechanical treatment may be needed only in selected regions, with dielectric models efficiently describing the surrounding material.

Multiscale Maxwell--time-dependent density functional theory (TDDFT)
provides a framework for describing light propagation in crystals~\cite{Yabana2012Multiscale}, while
quantum mechanics/classical electrodynamics (QM/ED) embedding addresses
molecular environments~\cite{Senn2009QMMM,Lopata2009Multiscale,Sakko2014Plasmon,Coccia2020Hybrid}.
SALMON provides real-time TDDFT for solids and molecules~\cite{Noda2019SALMON}.
Its conventional
multiscale driver assigns equal-size electronic groups to the macroscopic
TDDFT points~\cite{SALMON230}. A molecule near a nanostructure poses a different problem. The electric and magnetic fields vary across the molecule, and its quantum dynamics must evolve together with the dielectric response of the surrounding structure.

Table~\ref{tab:design-comparison} compares the design of related packages.
Among related developments, cp2k-rs exposes electronic-structure quantities to Python through worker processes~\cite{Holle2026CP2KRS}, and TorchFDTD supports bitwise-consistent restart of segmented FDTD runs with fixed simulation configurations~\cite{TorchFDTD110RunControl}.

AI assistants are increasingly used in software development and scientific
research~\cite{Yang2024SWEAgent,Lu2024AIScientist,Gottweis2026CoScientist}.
AI-generated code can duplicate existing implementations~\cite{Ma2026RepoReuse},
motivating software reuse~\cite{Lehtola2023Reuse,Jansen2026CodeDistiller}.
MaxwellLink and FermiLink provide agent skills and scientific workflows,
CASCADE develops reusable executable skills, and TURBOMOLE offers input
validation through the Model Context Protocol
(MCP)~\cite{MaxwellLinkSkills,Meng2026FermiLink,Huang2026CASCADE,TurbomoleMCP}.
TorchFDTD also provides an MCP interface for AI-assisted optical
simulation, with tool diagnostics documented in version 1.11.1~\cite{TorchFDTD111}.
AUQChem uses a reusable Skill tree to combine quantum-chemistry programs
on HPC systems under researcher supervision and to test predictions of
ultrafast molecular observables against calculations and
measurements~\cite{Vismarra2026AUQChem}.
DeePTB-Pilot integrates electronic-structure, molecular-dynamics and
quantum-transport tasks with workflow review, numerical diagnostics and
iterative refinement~\cite{Yang2026DeePTBPilot}.
In nonequilibrium physics, the relevant observables, and with them the required numerical resolution and computational cost, depend on the research question. AI assistance therefore needs reliable numerical modules and workflows that let the researcher weigh these choices.

\begin{table*}[!t]
\centering
\small
\setlength{\tabcolsep}{4pt}
\renewcommand{\arraystretch}{1.14}
\caption{Design comparison of selected light--matter simulation packages
(top) and AI research support in MaxwellLink, FermiLink, DeePTB-Pilot, AUQChem and SALMONpy
(bottom). Entries summarize mechanisms described in the cited releases, guides
and publications.}
\label{tab:design-comparison}

\begin{tabular}{@{}>{\raggedright\arraybackslash}p{0.23\textwidth}
>{\raggedright\arraybackslash}p{0.30\textwidth}
>{\raggedright\arraybackslash}p{0.42\textwidth}@{}}
\hline
\textbf{Software / version} & \textbf{Electronic and material models} & \textbf{EM-field coupling and parallel design} \\
\hline
SALMON 2.3.0~\cite{Noda2019SALMON,SALMON230} &
Real-space periodic and molecular RT-TDDFT &
Integrated multiscale driver with equal-size TDDFT MPI groups \\
Octopus 17~\cite{Octopus17Release,Octopus2026Developments,Bonafe2025FullMinimal} &
Real-space RT-TDDFT &
Multisystem Maxwell--TDDFT, including full minimal coupling on separate
Maxwell and matter grids \\
Elk 11.2.3~\cite{Elk1123}, exciting sodium~\cite{ExcitingSodiumRT} &
All-electron augmented-plane-wave electronic structure and RT response &
Electronic-structure solvers, with an exciting adapter demonstrated in this work \\
MaxwellLink 0.6.0~\cite{Ji2026MaxwellLink,MaxwellLink060} &
Model Hamiltonians, RT-TDDFT and molecular dynamics drivers &
Coupled EM and heterogeneous matter solvers via sockets or embedded drivers,
with independent parallelization \\
TorchFDTD 1.11.1~\cite{Park2026TorchFDTD,TorchFDTD111} &
Dispersive dielectric models &
GPU FDTD, discrete and spectral adjoints for inverse design, and checkpointed time evolution \\
SALMONpy (this work) &
Real-space RT-TDDFT, dispersive and nonlinear dielectric models &
Common FDTD domain with variable grid spacing, spatial E/H exchange,
material-specific MPI layouts, restart across layouts, and MDI/openPMD conventions \\
\hline
\end{tabular}

\par\medskip
\setlength{\tabcolsep}{3pt}
\begin{tabular}{@{}>{\raggedright\arraybackslash}p{0.12\textwidth}
>{\raggedright\arraybackslash}p{0.15\textwidth}
>{\raggedright\arraybackslash}p{0.14\textwidth}
>{\raggedright\arraybackslash}p{0.16\textwidth}
>{\raggedright\arraybackslash}p{0.16\textwidth}
>{\raggedright\arraybackslash}p{0.20\textwidth}@{}}
\hline
\textbf{Research support} &
\textbf{MaxwellLink 0.6.0}~\cite{MaxwellLinkSkills,MaxwellLinkAgentGuide} &
\textbf{FermiLink 0.5.1}~\cite{Meng2026FermiLink,FermiLink051,FermiLinkUsage051} &
\textbf{DeePTB-Pilot (2026)}~\cite{Yang2026DeePTBPilot} &
\textbf{AUQChem (2026)}~\cite{Vismarra2026AUQChem} &
\textbf{SALMONpy (this work)} \\
\hline
\textbf{AI knowledge} &
Source code and agent skills &
Package knowledge bases, skills and pipelines &
Structured retrieval from code, databases and literature &
Specialist Skill tree and reusable numerical routines &
Hook-delivered Skill, machine-readable catalog and module examples \\
\textbf{Workflow scope} &
Prompt-based coupled simulations and analysis &
Cross-domain research and reproduction campaigns &
Electronic-structure and quantum-transport workflows &
Ultrafast molecular dynamics and spectroscopy &
Mixed-model simulations and staged convergence \\
\textbf{Solver composition} &
Time-dependent EM--matter solvers linked by sockets or embedded drivers &
Package selection and task-level orchestration &
Typed electronic-structure, molecular-dynamics, machine-learning and transport tasks linked by a dependency graph &
Quantum-chemistry and dynamics codes assembled to predict observables &
Region-specific LD/CP and RT-TDDFT within a common FDTD evolution, with bidirectional field/current exchange \\
\textbf{Researcher role} &
Interactive requests and review of outputs &
Editable plans and agent-led task iteration &
Choice of physical approximations; review of workflows and key parameters &
Supervise workflows and decide whether to refine them based on benchmark comparisons &
Joint choice of models, observables and accuracy--cost trade-offs; ground-state and convergence decisions \\
\textbf{Validation and audit} &
Agent tests of script execution and returned results (v0.4.0 guide) &
Planner/auditor and task reports &
Graph and parameter checks, physical diagnostics, adaptive refinement and surrogate validation against DFT &
Checks against independent calculations and measurements &
Input and state audits, conservation checks, observable-specific convergence and hash-bound approvals \\
\textbf{HPC execution} &
Agent-assisted local and Slurm runs &
Job-aware loops and multi-task HPC workflows &
Asynchronous local, Slurm and cloud tasks &
HPC job scripts and execution &
Resource estimates, researcher-confirmed Slurm requests and job reconciliation \\
\textbf{Research continuity} &
Project inputs, scripts and outputs &
Task logs, persistent memory and repository checkpoints &
Provenance-linked artifacts, checkpoints and workflow resumption &
Example prompts, reference outputs and tolerances &
Decision and run records, verified checkpoints, trial reuse and session notes \\
\hline
\end{tabular}
\end{table*}

SALMONpy brings these levels of description together in a common
finite-difference time-domain (FDTD) domain. A dispersive or nonlinear
dielectric can describe the optical surroundings, while a selected region
can use semilocal or hybrid RT-TDDFT and resolve the spatial response of a
molecule. Variable grid spacing, hierarchical MPI and restart across MPI
layouts support local trials and high-performance computing (HPC)
workflows. Explicit physical interfaces let
the same numerical modules work with external solvers and structure
tools, including exciting, ASE and phonopy. The Python package has
been tested on Linux, Apple Silicon macOS and Windows.

Two applications illustrate how these modules couple classical
electrodynamics and RT-TDDFT. In a dispersive multilayer cavity,
the electromagnetic field drives a local HSE06 silicon response,
whose current feeds back into FDTD (Section~\ref{sec:si-cavity}).
Near a gold nanostructure, spatially varying electric and magnetic
fields drive a molecule whose induced dipole feeds back into the
EM-field (Section~\ref{sec:gold-molecular-nearfield}).

The same modular design lets AI assistants assemble simulations from
tested components. Machine-readable guidance helps assistants propose
models, observables and numerical settings so that researchers can weigh
accuracy against computational cost. SALMONpy records the resulting
decisions alongside audited inputs and saved states
(Section~\ref{sec:ai-workflows}).
\raggedbottom

\section{Software design and methods}
\label{sec:design}

\begin{figure*}[p]
  \centering
  \includegraphics[width=0.61\textwidth]{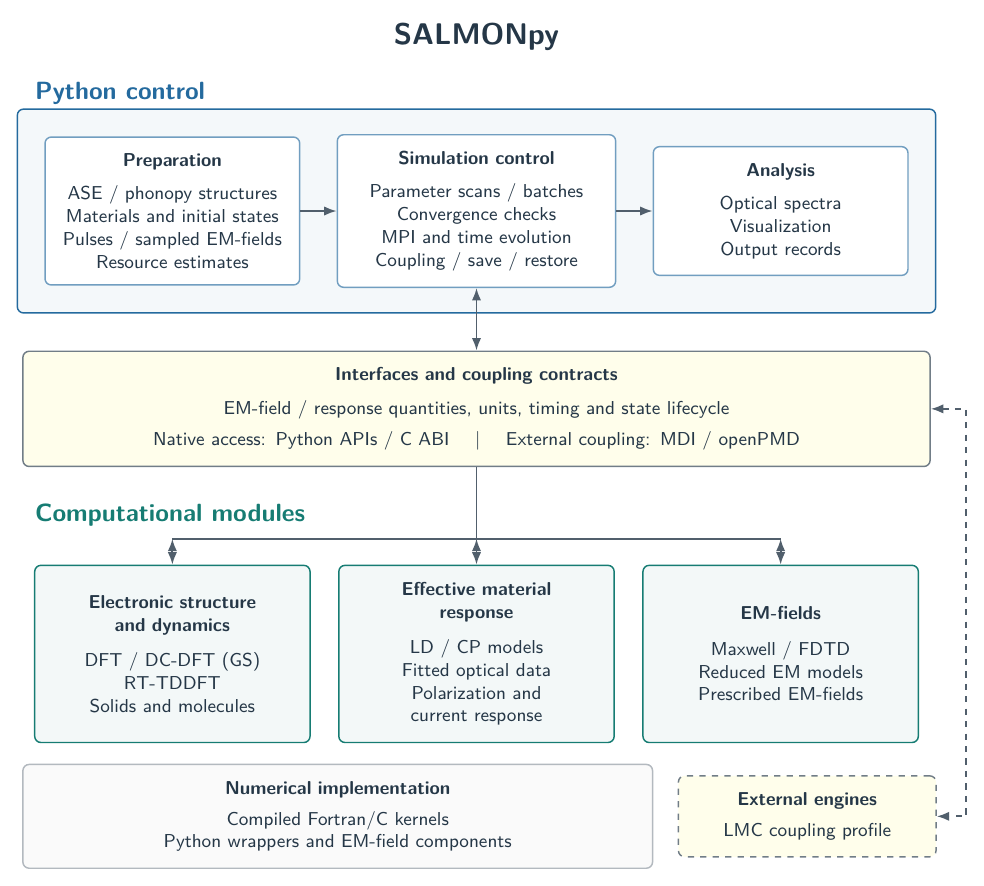}
  \caption{Overall architecture of SALMONpy. Python coordinates preparation, simulation and analysis. Interface contracts define how numerical modules
  operate independently or in coupled simulations. The dashed connection
  indicates the interface to external engines, detailed in Fig.~\ref{fig:external-connection}.}
  \label{fig:architecture}
\end{figure*}

\subsection{Overall architecture}

Python prepares structures, driving EM-fields and initial states and coordinates the Fortran and C solvers through Python application programming
interfaces (APIs) and a C application binary interface (ABI)
(Fig.~\ref{fig:architecture}). Density functional theory (DFT) provides
ground states, real-time TDDFT (RT-TDDFT) evolves electronic states,
Lorentz--Drude (LD) and critical-point (CP) models describe dielectric
responses, and FDTD propagates EM-fields. Each material state can be tested
under a prescribed drive and reused in coupled simulations.

\begin{figure*}[p]
  \centering
  \includegraphics[width=0.96\textwidth]{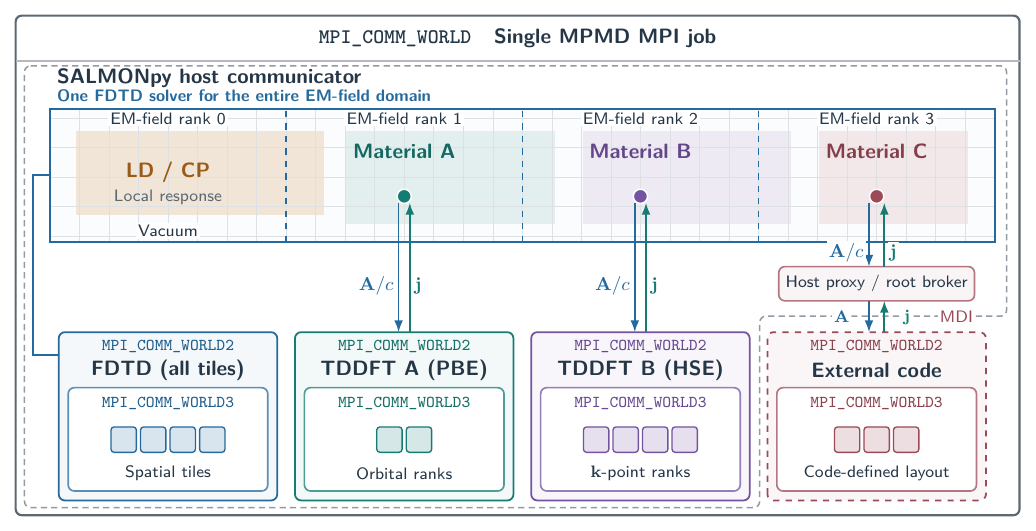}
  \caption{Material-model assignment and hierarchical MPI organization.
  A single FDTD solver covers the macroscopic domain. Dashed blue lines
  delimit spatial tiles independently of the material map. The illustrated
  response models comprise local LD/CP media, independent native TDDFT points
  (A and B), and an external response model (C). The host proxy and root broker
  route the external exchange through MDI. The host uses $\mathbf A/c$, and
  the light--matter coupling (LMC) interface uses $\mathbf A$. Both return
  charge-current density $\mathbf j$. The nested boxes represent the job-wide, solver-local and internal communicator scopes, with \texttt{MPI\_COMM\_WORLD2} and
  \texttt{MPI\_COMM\_WORLD3} as schematic names. The model placement and rank
  allocations are illustrative.}
  \label{fig:mpi-hierarchy}
\end{figure*}

SALMON's conventional multiscale TDDFT driver assigns equal-size MPI groups
to its macroscopic TDDFT points~\cite{SALMON230}. SALMONpy generalizes this
scheme by separating the material map from the parallel layout
(Fig.~\ref{fig:mpi-hierarchy}). A single FDTD solver spans the macroscopic domain and advances local
LD/CP states. Each TDDFT point can have its own electronic structure,
exchange--correlation functional, numerical grid and MPI rank allocation.

Python partitions the host communicator into EM-field and material-response
groups through \texttt{ParallelContext} using \texttt{MPI\_Comm\_split}.
FDTD distributes spatial tiles within its communicator. Native TDDFT
groups further distribute ranks over $\mathbf{k}$ points, orbitals and
real-space domains.
External codes retain their own program-local communicators and internal
parallelization. When the MolSSI Driver Interface (MDI) communicates over MPI, the host and engines run in a single multiple-program multiple-data (MPMD) job with MDI-provided code-local communicators. On the host side, response proxy groups route exchanges with external engines through the program-root broker.

As FDTD advances, group leaders pass EM-fields to the assigned material
models and return their currents to the grid. Several FDTD steps can fall
within one electronic interval. Because the electronic cost depends on the
number and complexity of the TDDFT states, the material map lets users
concentrate quantum calculations in the regions of interest.

A checkpoint at an accepted coupling step captures the EM-field and
material states together. On restart, the same grid values and orbitals
can be redistributed over a different set of FDTD tiles or electronic MPI
ranks, including for molecular and hybrid-functional states
(Section~\ref{sec:hierarchical-mpi-validation}).

\subsection{Real-time TDDFT for solids and molecules}
\label{sec:tddft}

The electronic modules use SALMON's real-space DFT and TDDFT with
norm-conserving pseudopotentials~\cite{Noda2019SALMON}. The orbitals evolve self-consistently
from a prepared ground state. We use Hartree atomic units ($e=\hbar=m_e=1$,
electron charge $-e$), with Bohr radius $a_0$, Hartree energy $E_h$, and
time unit $t_{\rm au}=\hbar/E_h$. We express EM-fields in Gaussian units
($c\simeq137.036$ in atomic units).

For a periodic solid, the cell-periodic Bloch orbitals $u_{\nu\mathbf{k}}$ obey
the velocity-gauge equation
\begin{equation}
 \begin{aligned}
 i\partial_t u_{\nu\mathbf{k}}(\mathbf r,t)
 &=\hat h^{\mathrm V}_{\mathbf{k}}(t)u_{\nu\mathbf{k}}(\mathbf r,t),\\
 \hat h^{\mathrm V}_{\mathbf{k}}(t)
 &=\frac12\left[-i\nabla+\mathbf{k}+\frac{\mathbf A(t)}{c}\right]^2
 +v_{\mathrm{loc}}(\mathbf r,t)
 +\hat V_{\mathrm{nl},\mathbf{k}}[\mathbf A(t),\gamma(t)].
 \end{aligned}
 \label{eq:tddft-evolution}
\end{equation}
Here $\nu$ indexes bands, $\mathbf k$ is the Bloch wave vector, $\mathbf A$ is the
EM vector potential, and $\gamma$ is the one-particle density matrix. The
local potential $v_{\mathrm{loc}}$ includes ionic, Hartree and exchange--correlation terms.
The nonlocal operator includes the pseudopotential and, for hybrids, exchange,
with phases consistent with $\mathbf A$. For a uniform driving EM-field,
$\mathbf E=-c^{-1}\partial_t\mathbf A$. The periodic module returns the physical
charge-current density
$\mathbf j=\Omega_{\rm el}^{-1}\int_{\Omega_{\rm el}}\mathbf j_{\rm micro}\,d^3r$,
where $\Omega_{\rm el}$ is the electronic unit-cell volume and
$\mathbf j_{\rm micro}$ includes Brillouin-zone weights. The interface reverses the sign of SALMON's electron-number current
to obtain the charge current.

For an isolated molecule in the electric-dipole approximation, a spatially
uniform electric field enters the length-gauge Hamiltonian as
\begin{equation}
 \hat h^{\mathrm L}(t)
 =-\frac12\nabla^2+v_{\mathrm{loc}}(\mathbf r,t)
 +\hat V_{\mathrm{nl}}[\gamma(t)]
 +(\mathbf r-\mathbf r_0)\cdot\mathbf E(t),
 \label{eq:molecular-length-gauge}
\end{equation}
where $\mathbf r$ and $\mathbf r_0$ are TDDFT coordinates. For the native uniform drive, $\mathbf r_0=0$. Shifting the origin adds only a spatially constant potential.

\begin{figure*}[!t]
 \centering
 \includegraphics[width=0.77\textwidth]{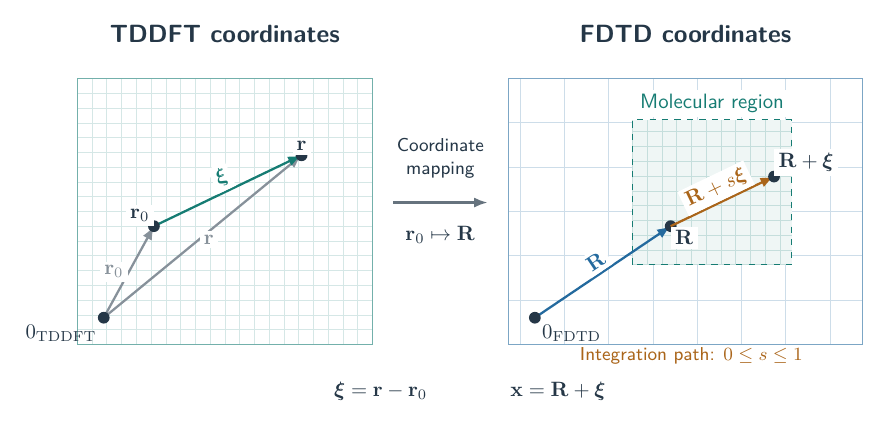}
 \caption{Coordinate correspondence between a molecular TDDFT calculation
 and the FDTD domain, shown schematically in two dimensions with aligned axes.
 The TDDFT integration center $\mathbf r_0$ is placed at the molecular
 position $\mathbf R$ in FDTD coordinates. An electronic point $\mathbf r$
 has the relative coordinate $\boldsymbol\xi=\mathbf r-\mathbf r_0$ and
 maps to $\mathbf x=\mathbf R+\boldsymbol\xi$. The orange segment traces the
 integration path $\mathbf R+s\boldsymbol\xi$ used to evaluate the EM-field
 potentials. The molecular region is enlarged for visibility. The position
 $\mathbf R$ need not coincide with an FDTD node.}
 \label{fig:coordinate-mapping}
\end{figure*}

For a spatially varying EM-field, the molecular Hamiltonian becomes
\begin{equation}
 \begin{aligned}
 \hat h^{\mathrm{NF}}(t)
 &=\frac12\left[-i\nabla+
 \frac{\mathbf A_{\mathrm{mag}}(\mathbf r-\mathbf r_0,t)}{c}\right]^2
 +v_{\mathrm{loc}}(\mathbf r,t)\\
 &\quad+\hat V_{\mathrm{nl}}[\mathbf A_{\mathrm{mag}}(t),\gamma(t)]
 +V_E(\mathbf r-\mathbf r_0,t).
 \end{aligned}
 \label{eq:molecular-nearfield-hamiltonian}
\end{equation}
For aligned axes, the TDDFT integration center $\mathbf r_0$ corresponds to
the molecular position $\mathbf R$ in the FDTD domain. A point at
$\boldsymbol{\xi}=\mathbf r-\mathbf r_0$ maps to the FDTD coordinate $\mathbf x=\mathbf R+\boldsymbol{\xi}$
(Fig.~\ref{fig:coordinate-mapping}). We use the multipolar gauge to
construct the driving potentials from the electric field and magnetic
induction along the straight path from the molecular integration center
to each electronic grid point. The electric coupling is given
by~\cite{IwasaNobusada2009,Takenaka2021}
\begin{equation}
 V_E(\boldsymbol{\xi},t)=\boldsymbol{\xi}\cdot
 \int_0^1\mathbf{E}_{\mathrm{drive}}
 (\mathbf{R}+s\boldsymbol{\xi},t)\,ds,
 \label{eq:molecular-electric-drive}
\end{equation}
The magnetic vector potential is
\begin{equation}
 \mathbf{A}_{\mathrm{mag}}(\boldsymbol{\xi},t)
 =-\boldsymbol{\xi}\times\int_0^1s\,
 \mathbf{B}_{\mathrm{drive}}(\mathbf{R}+s\boldsymbol{\xi},t)\,ds.
 \label{eq:molecular-magnetic-drive}
\end{equation}
$\mathbf E_{\mathrm{drive}}$ and $\mathbf B_{\mathrm{drive}}$ are the driving
electric field and magnetic induction in FDTD coordinates. The magnetic
potential enters the kinetic operator and nonlocal phases.
For a uniform electric field and zero magnetic coupling,
Eq.~\ref{eq:molecular-length-gauge} is recovered.

Built-in exchange--correlation treatments include the Perdew--Zunger
local-density approximation (PZ-LDA), Perdew--Burke--Ernzerhof (PBE),
Tran--Blaha modified Becke--Johnson (TB-mBJ), Heyd--Scuseria--Ernzerhof
(HSE06), PBE0 and molecular B3LYP (Becke three-parameter Lee--Yang--Parr).
Libxc~\cite{Lehtola2018Libxc} supplies semilocal and combined functionals,
including selected global and range-separated hybrid generalized-gradient
approximations (GGAs) for ground-state calculations.

Propagation with hybrid functionals uses adaptively compressed exchange
(ACE)~\cite{Lin2016ACE}, learned ACE and symmetry-based fast Fourier
transform (FFT) reuse~\cite{Otobe2026LearnedACE}. For periodic HSE06,
$\mathbf{k}$-point reduction propagates weighted representatives of equivalent
points under crystal operations that preserve the driving EM-field. With
full $\mathbf{k}$ sampling, crystal symmetry can still eliminate repeated
FFTs on equivalent real-space rows. Hermitian symmetry independently
allows the two orderings of an orbital pair to share one exchange-potential
evaluation.

SALMONpy provides 25 crystal symmetry templates derived from spglib
2.8.0~\cite{Togo2024Spglib}. Before writing \texttt{sym.dat}, the preparation
tool verifies the template checksum and checks that the selected operations
form a group compatible with the cell, atomic species and positions,
real-space grid and $\mathbf{k}$-point mesh.

Fully relativistic pseudopotentials and spinor orbitals enable spin--orbit
coupling and noncollinear density, with spinor exchange in selected hybrid
ground-state calculations.

SALMONpy bundles the SALMON 2.3 divide-and-conquer DFT and
linear combination of fragment orbitals (DC-LCFO) routines for ground-state
preparation~\cite{YamadaOtobe2027DC}. Users select these options in a SALMON
namelist and run it with the solver executable. The public in-process
Python ground-state API generates a conventional DFT namelist.

\subsection{LD and critical-point material models}
\label{sec:cp-materials}

In dielectric regions, fitted optical models represent material responses
using auxiliary polarization states. SALMONpy uses the CP representation~\cite{Etchegoin2006CP} with the
$\exp(-i\omega t)$ convention,
\begin{equation}
 \epsilon(\omega)=\epsilon_\infty+
 \sum_k\frac{a_k-i\omega b_k}
 {\omega_{0k}^{2}-\omega^{2}-i\Gamma_k\omega}.
 \label{eq:cp-permittivity}
\end{equation}
Here $\omega$ is the angular frequency, $\epsilon_\infty$ is the background
permittivity, and $a_k,b_k$ are real fitting coefficients for term $k$, with
resonance frequency $\omega_{0k}$ and damping rate $\Gamma_k$. Setting $b_k=0$ and
$a_k=f_k\omega_p^2$ gives the LD form~\cite{Rakic1998LD}, with oscillator
strength $f_k$ (dimensionless) and plasma frequency $\omega_p$. The
coefficient $a_k$ has units $t_{\rm au}^{-2}$, while $b_k$, frequencies and damping rates have units $t_{\rm au}^{-1}$. FDTD represents the dispersive polarization
$\mathbf P(\omega)=[\epsilon(\omega)-\epsilon_\infty]\mathbf E(\omega)/(4\pi)$
(in Gaussian units) using auxiliary states.

For oxides with an absorption edge, CP terms approximate a Cody--Lorentz
reference with an Urbach tail~\cite{Ferlauto2002CL}. The optical catalog
records the source, parameters, calibration band, fit diagnostics and checksums for scalar and tensor models. Model loading verifies fit identity and passivity. The FDTD material
map retains the dataset and fit identifiers
(Section~\ref{sec:optical-model-comparison}).

\subsection{FDTD propagation and material response}
\label{sec:fdtd}

The FDTD solver propagates the classical electric field $\mathbf E$ and
magnetic field $\mathbf H$ on a Yee grid~\cite{Yee1966}. For a scalar background $\epsilon_\infty(\mathbf x)$
and unit permeability, the coupled equations in Gaussian atomic units are
\begin{equation}
 \begin{aligned}
 \epsilon_\infty(\mathbf x)\,\partial_t\mathbf E
 &=c\nabla\times\mathbf H-4\pi(\mathbf j_{\mathrm{mat}}
 +\mathbf j_{\mathrm{ext}}),\\
 \partial_t\mathbf H&=-c\nabla\times\mathbf E.
 \end{aligned}
 \label{eq:fdtd-maxwell}
\end{equation}
The assigned material model supplies $\mathbf j_{\mathrm{mat}}$, and
$\mathbf j_{\mathrm{ext}}$ is an imposed source. For LD/CP media,
$\mathbf j_{\mathrm{mat}}=\partial_t\mathbf P$, with auxiliary states for
polarization $\mathbf P$ and electric displacement
$\mathbf D=\epsilon_\infty\mathbf E+4\pi\mathbf P$.
Periodic TDDFT integrates $\partial_t(\mathbf A/c)=-\mathbf E$ and returns
charge-current density. It uses $\epsilon_\infty=1$ in the absence of
background polarization. Molecular coupling exchanges sampled
$\mathbf E,\mathbf H$ and deposited currents
(Section~\ref{sec:molecular-feedback}).

Cell widths may vary along each Cartesian axis, so that fine cells resolve a
nanostructure while coarser cells cover the surrounding vacuum. On such a
grid, CP media couple to periodic TDDFT points placed in separate regions.
Metric-weighted interpolation maps the electric field to each point, and
its adjoint deposits the current on neighboring edges. These operations
preserve the work pairing between the point and grid.

For second-order frequency conversion, the serial coordinate-grid FDTD
solver propagates separate pump and generated EM-field states on a common
grid. A selected component of the undepleted pump drives the quadratic
polarization, with signed coefficient $d$ in pm/V. The SI polarization
$P_{\rm NL}^{\rm SI}=2\epsilon_0 d(E^{\rm SI})^2$ is converted to atomic
units ($\epsilon_0$ is the vacuum permittivity), and its interval-mean derivative
supplies the source-current density. For a sinusoidal vacuum wave,
$I=cE_0^2/(8\pi)$ in Gaussian units, or $I=3.5094\times10^{16}E_0^2$
in W/cm$^2$ with $E_0$ the peak electric field in atomic units. The LD or CP model
supplies linear dispersion in both states (Section~\ref{sec:optical-model-comparison}).

\subsection{Interface contracts for light--matter coupling}
\label{sec:interfaces}

\begin{figure*}[!t]
 \centering
 \includegraphics[width=0.82\textwidth]{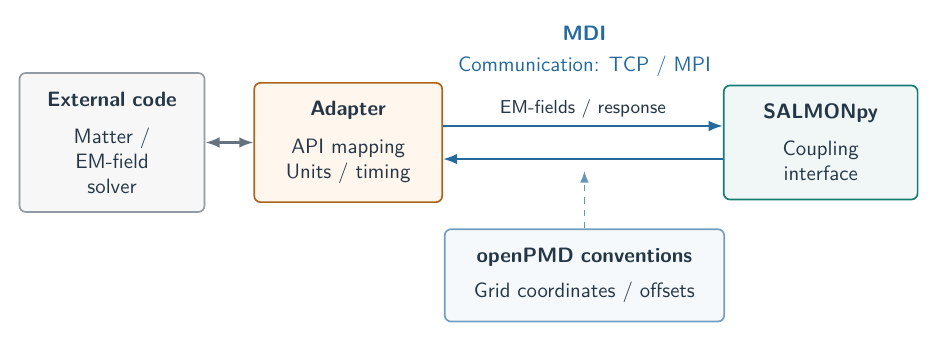}
 \caption{External coupling through the LMC profile. The adapter maps solver
  operations, units and timing to the interface conventions. MDI carries commands and
 numerical data over TCP or MPI. For spatial EM-field exchange, the optional
 grid-patch profile uses openPMD conventions for grid coordinates and component
 offsets, as indicated by the dashed arrow.}
 \label{fig:external-connection}
\end{figure*}

SALMONpy's light--matter coupling (LMC) profile defines how a host
and an external engine exchange driving EM-fields and material responses
(Fig.~\ref{fig:external-connection}). For periodic systems, the
velocity-gauge interface exchanges vector potentials and charge-current
densities. Adapters translate solver operations, units and timing.
MDI carries messages over Transmission Control Protocol (TCP) or
MPI~\cite{Barnes2021MDI,MDILibrary}, and spatial EM-field patches follow
openPMD 1.1.0 mesh conventions~\cite{OpenPMD110}.

The host checks that the adapter and solver agree on the drive, response
and time step before advancing. Checkpoints store the EM-field and
material states with the histories needed to resume at a common time
boundary. \ref{app:interface} gives the conventions for units,
identifiers and time sampling.

\subsection{Near-field representations and molecular response}
\label{sec:molecular-feedback}

The Hamiltonian in Eq.~\ref{eq:molecular-nearfield-hamiltonian}
supports prescribed or stored EM-field histories and bidirectional
coupling to FDTD through molecular source currents.

\subsubsection{Spatial transfer}

A local Cartesian patch covers the electronic grid, derivative halo and
nonlocal-pseudopotential paths. For FDTD data, spatial interpolation
evaluates the field components along each path from their staggered Yee
grid samples. Half-step magnetic-field samples are centered in time, and
$\mathbf B=\mathbf H$ in the vacuum patch. Line integration then converts
the sampled fields into the driving potentials in
Eqs.~\ref{eq:molecular-electric-drive} and~\ref{eq:molecular-magnetic-drive},
with the path split at cell boundaries. This spinless formulation
describes orbital magnetic motion.

\subsubsection{Sources and return EM-fields in coupled propagation}

An electric-dipole source produces the polarization change and current
density on the Yee component grid
$\Delta P_{i,\alpha}=w_{i,\alpha}\Delta p_\alpha/V_{i,\alpha}$ and
$j_{i,\alpha}=\Delta P_{i,\alpha}/\Delta t_e$. Here $V_{i,\alpha}$ is the
component's associated grid volume and $\sum_i w_{i,\alpha}=1$.
For a spatially resolved source, the transpose of the electric path-integral
operator maps signed charge density to polarization $\mathbf P$
over the EM-field patch. For fixed ions, the charge-density change is
$\Delta\rho=-e\Delta n$, with electron-number density $n$ in $a_0^{-3}$. The change in $\mathbf P$ over an electronic interval $\Delta t_e$
gives the electric source-current density. Including orbital magnetization yields
\begin{equation}
 \begin{aligned}
 \mathbf{j}_{\mathrm{src}}^{\ell+1/2}
 &=\frac{\mathbf{P}^{\ell+1}-\mathbf{P}^{\ell}}{\Delta t_e}
 +c\,\nabla_h\times\overline{\mathbf{M}}^{\ell+1/2},\\
 \overline{\mathbf{M}}^{\ell+1/2}
 &=\frac{\mathbf{M}^{\ell+1}+\mathbf{M}^{\ell}}{2}.
 \end{aligned}
 \label{eq:molecular-return-current}
\end{equation}
Here $\nabla_h\times$ denotes the discrete curl. The orbital magnetization
$\mathbf M=-\delta\langle\hat H\rangle/\delta\mathbf B$ is the negative
derivative of the Hamiltonian expectation value with respect to magnetic
induction, evaluated at fixed occupied orbitals with the nonlocal
contribution included.

Geometric integration deposits polarization onto the FDTD component grids.
Volume-weighted transpose maps for deposition and EM-field return preserve
the dipole, discrete charge continuity and source-current work pairing.
The patch must contain the support of the deposited polarization and
circulating magnetic currents.

Let $\Delta\mathbf P=\mathbf P-\mathbf P^0$, with $\mathbf P^0$ the initial
polarization. The injected bound charge is $\rho_P=-D_h\Delta\mathbf P$,
where $D_h$ is the discrete divergence. Its Coulomb interaction is already
included in the molecular Hartree potential. Following quantum
mechanics/molecular mechanics (QM/MM) embedding~\cite{Senn2009QMMM},
the drive subtracts the corresponding open-boundary longitudinal electric field:
\begin{equation}
 \begin{aligned}
 -D_hG_h\phi_P&=4\pi\rho_P,\quad
 \mathbf E_{\mathrm{self},L}=-G_h\phi_P,\\
 \overline{\mathbf E}_{\mathrm{drive}}
 &=\overline{\mathbf E}_{\mathrm{total}}-\overline{\mathbf E}_{\mathrm{self},L},\quad
 \mathbf H_{\mathrm{drive}}=\mathbf H_{\mathrm{total}}.
 \end{aligned}
 \label{eq:molecular-self-field}
\end{equation}
Here $G_h$ is the discrete gradient, $\phi_P$ the self-potential, and the
overbar denotes averaging endpoint electric fields over each FDTD step.
Because the initial FDTD state omits the ground-state charge, both injection
and subtraction use the induced charge. The longitudinal correction
retains radiation reaction~\cite{Lopata2009Multiscale} and the structure's
response, including image-charge effects. The Hamiltonian treats
interelectronic interactions electrostatically, so $\mathbf H$ is returned
directly. The self-field is evaluated by direct convolution, using the open-boundary discrete Green function of $-D_hG_h$ and the source transfer maps. The Coulomb
self-energy enters the work balance in
Section~\ref{sec:molecular-diagnostics}.

\subsubsection{Coupled advancement and diagnostics}
\label{sec:molecular-diagnostics}

The feedback stepper couples one spinless, fixed-ion molecule to FDTD on
aligned Cartesian grids with unit permeability ($\mu=1$). The stepper iterates EM-field and polarization endpoints within each
electronic interval.
Each trial starts from the accepted states, advances FDTD through $m$
substeps ($\Delta t_f=\Delta t_e/m$), and updates the molecule using the
corrected EM-fields. Endpoint mixing and absolute and relative tolerances
control convergence.

Diagnostics compare EM-field work, molecular-drive work and Coulomb
self-energy. Magnetic-work and Faraday residuals assess magnetic transfer.
Joint checkpoints retain the EM-field, electronic state and source history.
Convergence of the target observable can be assessed by varying both grids,
source support, time steps and coupling tolerances.

\subsection{Python interfaces and example calculations}
\label{sec:workflows}

Python examples define cases with explicit initial states, driving
EM-fields and numerical settings. MPI groups can propagate copies of one
ground state under different drives or process batches of structures.
The ASE interface~\cite{ASE2017} passes positions and lattice vectors to
the electronic modules, preserving atom order and converting units.

Thermal lattice configurations enable calculations of lattice-induced
dephasing~\cite{YamadaYabana2026Dephasing}. SALMONpy interfaces with phonopy~\cite{Phonopy2023,Togo2023Phonopy} for thermal sampling and
special displacements~\cite{Zacharias2016OneShot,Zacharias2020SpecialDisplacement}.
The \texttt{read\_qe\_phonons} interface imports Quantum ESPRESSO (QE)
force constants~\cite{Giannozzi2009QE,Giannozzi2017QE} and returns a
validated phonopy object. Each snapshot provides fixed ionic coordinates
for ground-state and TDDFT calculations, with temperature and displacement
settings retained for reuse.

Under Tomohito Otobe's direction, \mbox{OpenAI Codex} assisted with code
development and numerical postprocessing, and \mbox{Anthropic Claude} assisted
with software design, code review and parts of the implementation.
He reviewed and verified the resulting code and analyses.
Section~\ref{sec:si-ai-convergence} documents the Codex sessions used to
evaluate the workflow.

\section{Research harness, Skills, and workflows for AI-assisted research}
\label{sec:ai-workflows}

Recent agent frameworks coordinate reusable scientific
tasks~\cite{TurbomoleMCP,Meng2026FermiLink,Huang2026CASCADE}.
DeePTB-Pilot uses dependency graphs and physical diagnostics to guide
adaptive refinement of electronic-structure and transport calculations,
including band-edge sampling and transport-parameter sensitivity.
Researchers review workflows and select
foundational physical approximations~\cite{Yang2026DeePTBPilot}.
El Agente Gr\'afico uses typed execution graphs to constrain state
transitions, record provenance and locate decisions made by the
agent~\cite{Bai2026AgenteGrafico}.

\begin{figure*}[!t]
 \centering
 \includegraphics[width=0.88\textwidth]{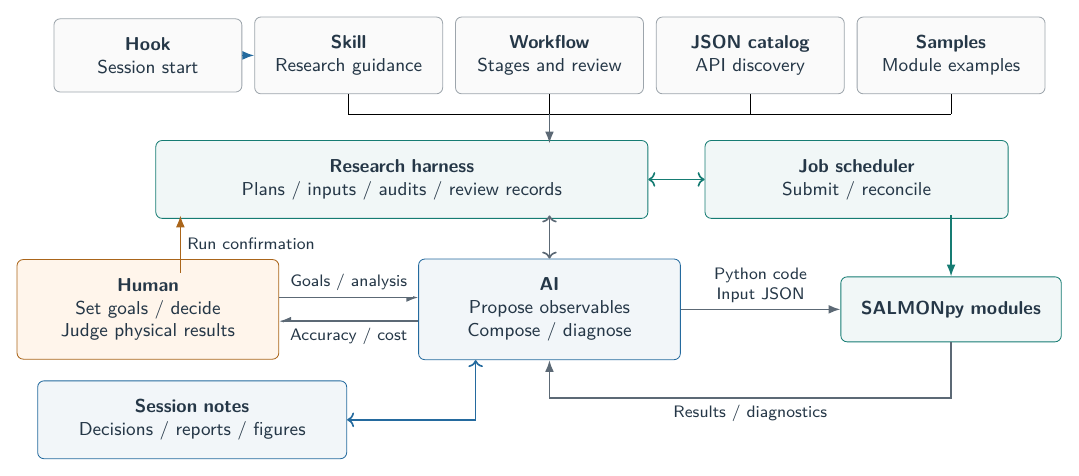}
 \caption{AI-assisted research workflow. The researcher and assistant discuss
 observables, accuracy and cost. The harness links reviewed inputs and audit records to researcher
 confirmation and job submission, then matches scheduler records with the
 submission request. Session notes carry decisions, reports and figures across sessions.}
 \label{fig:ai-workflow}
\end{figure*}

The cavity and molecular near-field examples
(Secs.~\ref{sec:si-cavity} and~\ref{sec:gold-molecular-nearfield}) use
different driving fields and material responses. SALMONpy exposes these
coupling choices to the assistant, which can propose models, observables
and numerical checks for the researcher to review. The researcher weighs
accuracy against cost using convergence trials for the chosen observables
(Fig.~\ref{fig:ai-workflow}). The harness links these decisions to audited
inputs and saved states.

\subsection{From the session Hook to task discovery}

At session start, the Hook supplies Skill guidance and records its version.
Workflows cover ground-state preparation, crystal response, optical fitting,
FDTD, mixed materials and molecular near-field coupling.

Through \texttt{salmonpy.manual}, assistants search a JavaScript Object
Notation (JSON) catalog of APIs, guides and examples that distinguishes verified interface contracts
from research guidance. Python and JSON examples illustrate adaptable
combinations of modules.

\subsection{Research harness and stage records}

The harness, \texttt{salmonpy.research}, stores versioned proposals and
input snapshots. Audits check input validity, rank-dependent MPI collective
mismatches, dependencies and saved states. Hashes bind researcher confirmation
to the audited inputs. Separate ground-state (GS) adoption records link
reviewed states to subsequent response calculations.

In the single-case Slurm workflow, the researcher confirms the reviewed
proposal before submission. Jobs use fixed input copies and verify the
executable checksum. The harness reconciles the recorded submission request
with the scheduler's job record and can query that request if a reply is lost.

\subsection{Joint planning of accuracy and computational cost}

To compare accuracy and cost, the assistant proposes numerical settings,
a finite series of trials and plots for assessing the relevant observables.
For FDTD, the proposal can vary mesh spacing in the materials, vacuum,
interfaces and perfectly matched layers (PML), as well as time step and
duration. Resource estimates account for ranks, threads and memory,
including separate allocations for the material models. The harness
records the proposed trials and audits their inputs. Local measurements can inform an HPC plan, with extrapolated costs identified as such.

In independent Codex sessions covering optical
fitting, GS convergence, saved-GS response, mixed LD--TDDFT and molecular
near-field coupling, the assistants used the Skill to propose these
trade-offs. The estimated memory for CP auxiliary states agreed with
direct evaluation.

For hybrid calculations, the assistant checks symmetry and backend
compatibility before proposing an MPI layout. The harness estimates
exchange time and memory for eligible FFT schemes. When the predicted
times are close, the researcher chooses a scheme and the harness audits
the revised input (\ref{app:hybrid-estimate}).

\subsection{Execution, convergence, and review}

\begin{figure}[htbp]
 \centering
 \includegraphics[width=\columnwidth]{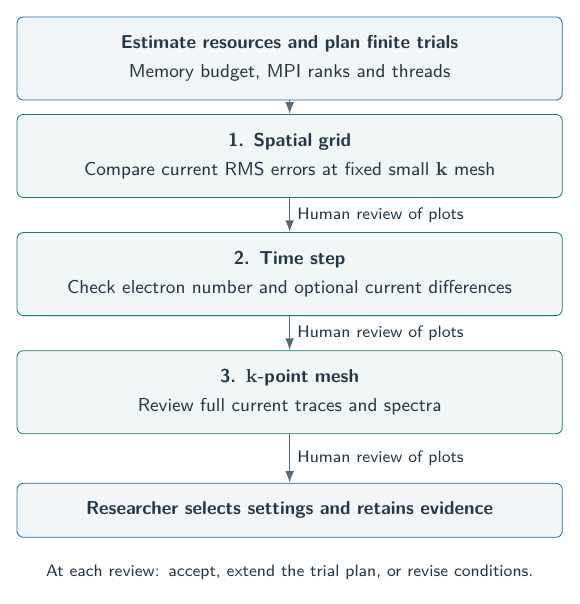}
 \caption{Resource planning and successive electronic-response convergence
 checks. Finite trial sequences produce comparison plots for selecting
 conditions or replanning. The researcher assesses $\mathbf{k}$-point convergence from
 the full current traces and spectra.}
 \label{fig:convergence-workflow}
\end{figure}

The collective GS interface exports converged states for SCF residual
review and reuse. For electronic response, the workflow tests the spatial grid, the time step and then the $\mathbf{k}$-point mesh (Fig.~\ref{fig:convergence-workflow}). The first two stages use a small, fixed $\mathbf{k}$ mesh. Trials share the
structure, pseudopotentials, functional, excitation and duration. Grid and
$\mathbf{k}$-point trials use matching ground states. Time-step trials start
from copies of the same state.

Grid refinement compares current traces at common times. Time-step
trials check electron-number conservation and can also compare current
components (\ref{app:convergence-tests}). With the spatial grid
and time step fixed, the workflow overlays the full current traces and
spectra for the $\mathbf{k}$-point trials. The researcher reviews the
results at each stage and chooses whether to accept the settings or
extend the trials. The required $\mathbf{k}$-point sampling depends on
the observable and the detail needed in its time trace or spectrum
(Section~\ref{sec:si-ai-convergence}).

\subsection{Diagnosis, recovery, and saved-state reuse}

After an interruption, the assistant examines existing records and
proposes recovery using compatible checkpoints and completed trials.
Markdown notes retain decisions, reports and figures, with attachments
verified on reopening. Saved outputs enable report regeneration, and
solver checkpoints retain numerical states for restart.

\section{Validation and applications}
\label{sec:validation}

Sections~\ref{sec:si-cavity} and~\ref{sec:gold-molecular-nearfield}
present two representative applications of coupled classical
electrodynamics and RT-TDDFT. The other examples cover nonlinear optical
responses, mixed-material propagation, thermal sampling and all-electron
solver integration. The Si laser-excitation study illustrates AI-assisted
selection of conditions from local trials to HPC planning.
\ref{app:benchmark-settings} lists the numerical settings for the
coupling and electronic-response examples.

\subsection{Linear and nonlinear optical materials}
\label{sec:optical-model-comparison}

The optical catalog records scalar and tensor responses, data sources and
calibration intervals. The supplementary file
\nolinkurl{salmonpy-supplementary.pdf} shows fits for ten scalar
entries (Figs.~S1 and S2). The catalog includes the following model families.

\begin{itemize}
 \item Scalar LD or CP models: Al, Au, Ag, Cu, Cr, W, Ti, Ni, Pt, Si, GaAs,
 SiO$_2$, Al$_2$O$_3$, TiO$_2$, Ta$_2$O$_5$, HfO$_2$, SiN, indium tin
 oxide (ITO), and TiN.
 \item Tensor LD models for coordinate-grid FDTD: hexagonal boron nitride
 (hBN) and MgF$_2$.
 \item Frequency-domain models with separate scalar CP fits for FDTD:
 $\alpha$-MoO$_3$ and AlN for selected principal-axis responses, and Ge
 for an isotropic response.
 \item Linear dispersion with tabulated or estimated quadratic-response
 coefficients: bulk and X-cut film LiNbO$_3$, and GaP.
\end{itemize}

\begin{figure*}[!t]
 \centering
 \includegraphics[width=0.82\textwidth,height=0.75\textheight,keepaspectratio]{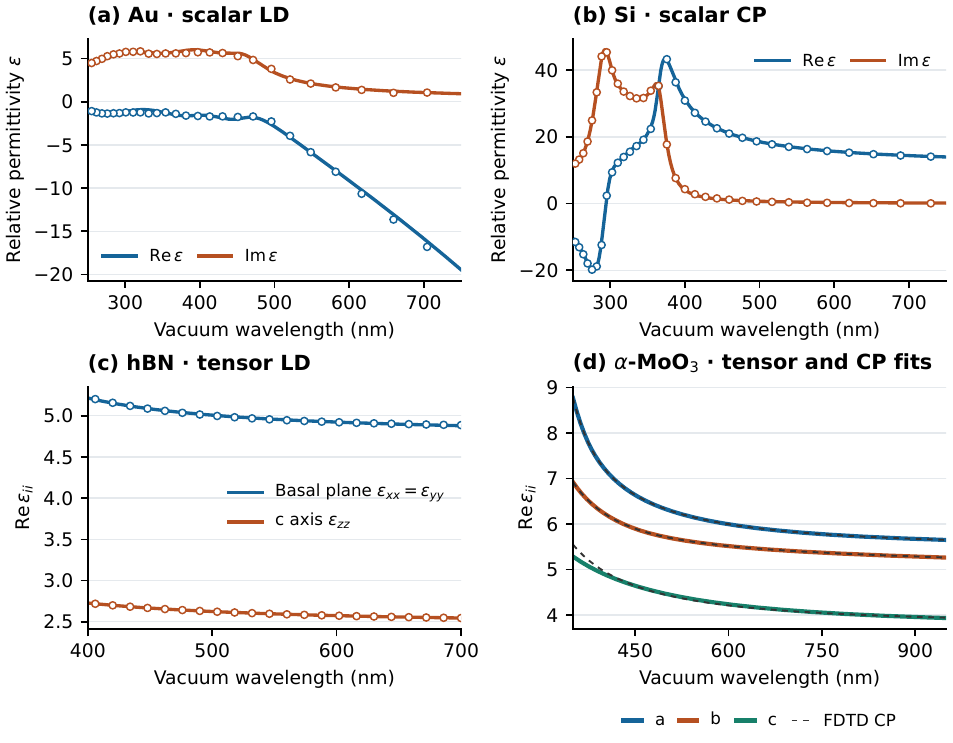}
 \caption{Representative linear responses from the SALMONpy optical catalog.
 (a) Scalar LD fit for Au~\cite{Johnson1972Optical}. (b) Scalar CP fit for
 Si~\cite{Aspnes1983Dielectric}. Open circles denote tabulated optical data.
 (c) Real principal components of the visible-range hBN LD tensor. The circles
 show squared refractive indices from the tabulated data~\cite{Grudinin2023HBN}.
 (d) Real principal components of the $\alpha$-MoO$_3$ frequency-domain
 tensor based on Toksumakov et al.~\cite{Toksumakov2026MoO3}. Dashed lines show
 the corresponding scalar CP approximations for FDTD.}
 \label{fig:optical-materials}
\end{figure*}

The optical fitting workflow was used to compare candidate models. Figure~\ref{fig:optical-materials} illustrates
scalar and tensor fits, including principal-axis CP approximations for
$\alpha$-MoO$_3$.
For scalar fits, the relative complex-permittivity error is
\begin{equation}
 r_\epsilon=\left[
 \frac{\sum_i|\epsilon_{\mathrm{model}}(\omega_i)
                   -\epsilon_{\mathrm{tab}}(\omega_i)|^2}
      {\sum_i|\epsilon_{\mathrm{tab}}(\omega_i)|^2}
 \right]^{1/2},
 \label{eq:permittivity-fit-error}
\end{equation}
where $\epsilon_{\mathrm{model}}$ and $\epsilon_{\mathrm{tab}}$ are the fitted
and tabulated permittivities at sampled frequencies $\omega_i$ in the
calibration interval. The six-term Au LD and five-term Si CP fits give
$r_\epsilon=4.11\%$ and $1.26\%$, respectively
(Fig.~\ref{fig:optical-materials}(a,b)). This measure is supplemented by the errors in individual components and in the absorption of low-loss regions.

\begin{figure*}[!tp]
 \centering
 \includegraphics[width=0.83\textwidth]{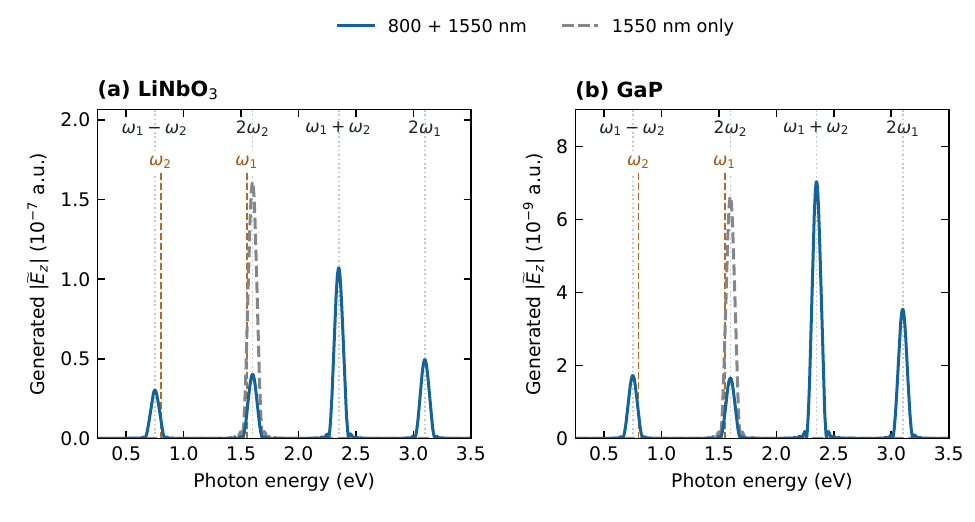}
 \caption{Transmitted nonlinear electric-field spectra at normal incidence
 in (a) a 700~nm X-cut LiNbO$_3$ membrane and (b) a 100~nm (110) GaP film
 in vacuum. Linear dispersion uses thin-film Sellmeier coefficients
 for LiNbO$_3$~\cite{Kovalevich2016LiNbO3} and a CP fit to bulk GaP
 data~\cite{Aspnes1983Dielectric,Borghesi1985GaP,Dean1966GaP,Bond1965Indices}.
 The pump polarization is along the optic axis ($z$) in LiNbO$_3$ and
 along $y\parallel[\bar{1}10]$ in GaP. The generated electric field is $z$-polarized
 in both films ($z\parallel[001]$ in GaP).
 The two-color pumps (800 and 1550~nm, 0.1~GW/cm$^2$ each) produce DFG
 ($\hbar(\omega_1-\omega_2)=0.75$~eV), SFG ($\hbar(\omega_1+\omega_2)=2.35$~eV), and
 second harmonics at $2\omega_2$ and $2\omega_1$. The single 1550~nm pump (0.4~GW/cm$^2$) provides a control.
 Gray dotted lines mark the expected generated frequencies. Orange dashed
 lines indicate the pump fundamentals $\hbar\omega_1=1.55$~eV (800~nm)
 and $\hbar\omega_2=0.80$~eV (1550~nm). The generated electric-field amplitude is
 $|\widetilde E_z(\omega)|=2|\sum_i h_i[E_z(t_i)-\bar E_z]e^{-\mathrm i\omega t_i}|/\sum_i h_i$,
 with Hann weights $h_i$ and the mean $\bar E_z$ over 84--180~fs.
 Film grid spacings are 2~nm (LiNbO$_3$) and 2.5~nm (GaP).}
 \label{fig:nonlinear-benchmarks}
\end{figure*}

The FDTD interfaces also support quadratic polarization sources. Under
two-color excitation, the LiNbO$_3$ and GaP spectra exhibit second-harmonic
generation (SHG), sum-frequency generation (SFG) and difference-frequency
generation (DFG). A single pump generates the corresponding second harmonic
(Fig.~\ref{fig:nonlinear-benchmarks}). Independent SHG and DFG intensity benchmarks were compared with undepleted-pump slab solutions that include internal reflections. With matched dispersion and nonlinear coefficients, the two agree to within 0.2\% on finer grids and 0.8\% on coarser grids across both observation windows. Using the original GaP frequency-domain dispersion instead gives a fine-grid DFG difference of about 4\%. The LiNbO$_3$ film
uses a bulk SHG coefficient, and the GaP DFG coefficient is estimated
by Miller scaling from bulk SHG measurements~\cite{Shoji1997Nonlinear}.

\subsection{Hierarchical MPI and repartitioned restart}
\label{sec:hierarchical-mpi-validation}

The first hierarchical MPI test (Fig.~\ref{fig:mpi-hierarchy}) used a
one-dimensional Maxwell solver with one EM-field rank and two independent
two-rank Libxc-PBE TDDFT groups. When updates were deliberately rejected
and retried, the run reproduced the uninterrupted EM-field and current
histories and numerical output streams exactly over 32 steps ($\Delta t=0.02$~a.u.).

To test restart across MPI layouts, a nonuniform $48\times4\times4$ FDTD grid
contained a 56-term CP TiO$_2$ slab~\cite{Siefke2016Materials} and a separate
Si response point treated with HSE06 and learned ACE ($8^3$ electronic grid,
shifted $2^3$ $\mathbf{k}$ mesh, four electrons and two occupied states).
The electronic and FDTD time steps were 0.01 and 0.0025~a.u., respectively.
The MPI allocation changed in both directions between two ranks (one
EM-field, one electronic) and six ranks (two EM-field, four electronic
with $2\times2$ orbital/spatial decomposition). Runs restarted from checkpoints at electronic step 47 and FDTD step 188 completed the remaining 17 electronic and 68 FDTD steps. Relative to the uninterrupted runs using the destination layouts, the
maximum absolute differences in charge-current density and EM-field arrays
were $9.76\times10^{-19}$ and $5.99\times10^{-19}$~a.u. After a restore failure, the previously accepted states and outputs were preserved, and the retry succeeded. The tests verify independent group execution and
continuation across these layouts.

\subsection{HSE06 response in a multilayer cavity}
\label{sec:si-cavity}

This example combines dispersive multilayers with an HSE06 RT-TDDFT
region that has its own MPI allocation. The electronic response and
the FDTD electromagnetic field are coupled in both directions.
We use a model multilayer cavity in which each mirror contains two TiO$_2$/SiO$_2$ pairs, modeled by a 56-term CP fit for
TiO$_2$~\cite{Siefke2016Materials} and an LD fit for
SiO$_2$~\cite{Rodriguez2016Oxides}. A 187.5~nm SiO$_2$ spacer separates
the mirrors. At one point in the spacer center, we coupled a periodic
Si$_8$ cell treated by HSE06 RT-TDDFT with learned ACE to the FDTD grid.
The Si site repeats periodically along $y$ and $z$.
At each of 10,336 electronic intervals, FDTD supplied $A_z/c$ at the
coupling site, and RT-TDDFT returned the Si charge-current density $j_z$.
The coupled run used four FDTD and twelve TDDFT ranks. The reference used
SiO$_2$ at the same site.
Both runs used the same normally incident $z$-polarized pulse, with
a 550~nm carrier wavelength, a peak intensity of $10^9$~W/cm$^2$
and a 10~fs $\sin^2$ envelope. Table~\ref{tab:benchmark-settings} lists the
numerical settings.

\begin{figure*}[!tp]
 \centering
 \includegraphics[width=0.83\textwidth]{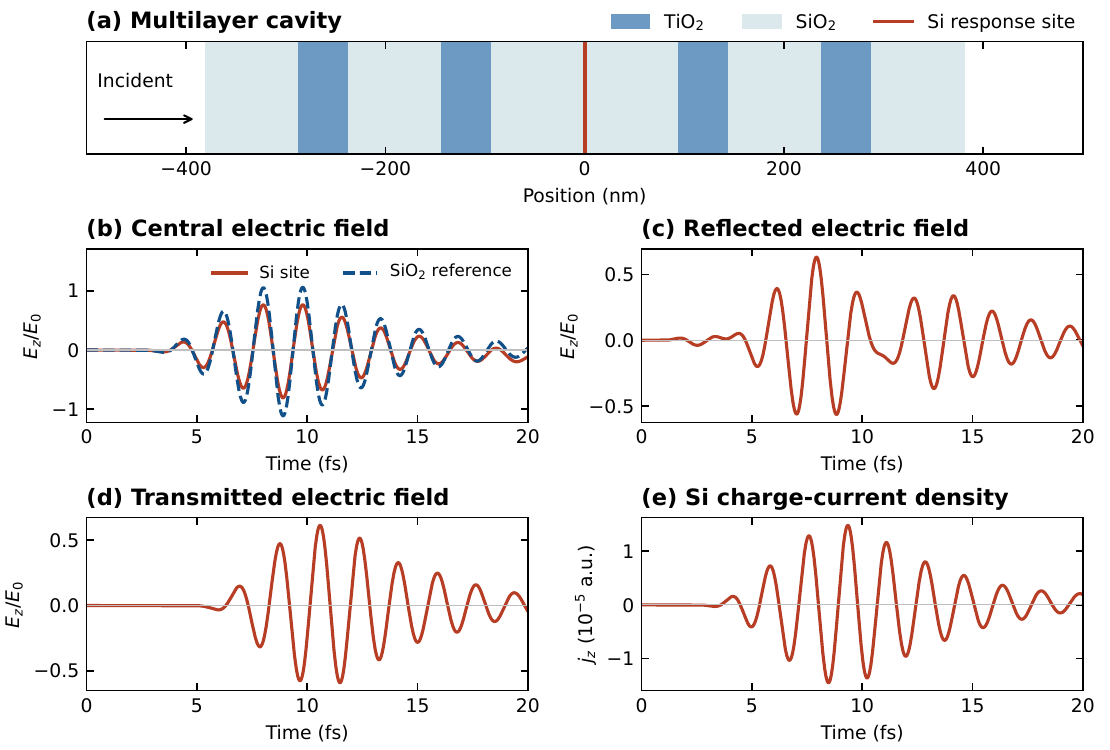}
 \caption{Response of the TiO$_2$/SiO$_2$ cavity with a Si TDDFT site. (a) Layer arrangement and central coupling site.
 (b) Local electric field at the central site for the coupled Si run
 (solid) and the SiO$_2$ reference (dashed). (c,d) Reflected and
 transmitted electric fields for the Si run, averaged over their
 respective monitor planes in vacuum. The reflected signal is obtained by subtracting
 the incident vacuum reference from the total front-monitor signal.
 $E_0$ is the absolute peak of the incident reference at that monitor.
 (e) The $z$ component of the Si charge-current density fed back to FDTD.}
 \label{fig:cavity-waveforms}
\end{figure*}

Figure~\ref{fig:cavity-waveforms} shows the electric field at the
coupling site, the reflected and transmitted waveforms, and the Si current.
Relative to the SiO$_2$ reference, the peak electric-field difference over
the 20.0~fs run was about 30\% of the incident peak at the center and about
0.26\% at each vacuum monitor. Replacing SiO$_2$ by the coupled Si response
thus changes the electric field mainly near the coupling site, with a much
smaller change reaching the monitors. The central value corresponds to a
Si site with an assigned FDTD volume of 0.5834~nm$^3$.
Figure~S3 of \nolinkurl{salmonpy-supplementary.pdf} shows how the
difference varies with position and time after averaging over $y$ at
fixed $z$.
Supplementary Movie~S1 (\nolinkurl{cavity-field-dynamics.mp4}) shows how
the electric field evolves in the two cavity runs, alongside the local
electric field and the Si current density fed back to FDTD.

\subsection{Molecular near-field excitation near a gold nanostructure}
\label{sec:gold-molecular-nearfield}

We placed a C$_2$H$_2$ molecule 2.56~nm from the apex of a
$10.16\times6.77\times6.77$~nm gold ellipsoid in vacuum. A four-pole LD model fitted to measured optical constants of gold~\cite{Johnson1972Optical}
described the nanostructure. An 800~nm, $x$-polarized pulse propagated
along $z$ with a duration of 9.68~fs and an electric-field amplitude of
$10^{-4}$~a.u. A local FDTD patch supplied spatial EM-fields to
fixed-ion PZ-LDA TDDFT (\ref{app:benchmark-settings}).

\begin{figure*}[!tp]
 \centering
 \includegraphics[width=0.90\textwidth]{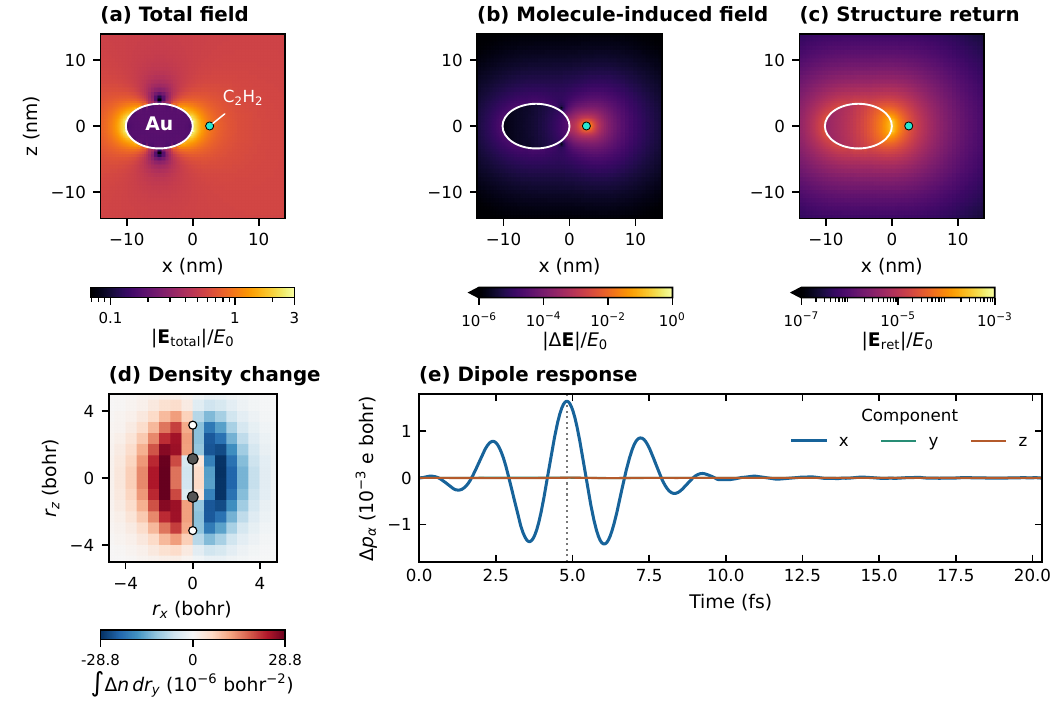}
 \caption{Near-field excitation of C$_2$H$_2$ by an 800~nm pulse near a
 gold ellipsoid. (a)--(c) Electric-field magnitudes
 $|\mathbf E_{\rm total}|/E_0$, $|\Delta\mathbf E|/E_0$, and
 $|\mathbf E_{\rm ret}|/E_0$ in the FDTD $xz$ plane at 4.81~fs (logarithmic
 scales). White contours mark gold and cyan markers the molecule.
 Here $\Delta\mathbf E=\mathbf E_{\rm total}-\mathbf E_{\rm illum}$,
 $\mathbf E_{\rm ret}=\Delta\mathbf E-\mathbf E_{\rm dip,vac}$, and
 $E_0$ is the incident electric-field amplitude.
 $\mathbf E_{\rm illum}$ is the electric field without the molecule and
 $\mathbf E_{\rm dip,vac}$ the dipole's direct electric field in vacuum.
 (d) TDDFT density change $\int\Delta n\,dr_y$ with carbon (gray) and
 hydrogen (white) nuclei. (e) Dipole components $\Delta p_\alpha$
 ($\alpha=x,y,z$) as functions of time. The dotted line marks the snapshot time.}
 \label{fig:au-c2h2-nearfield}
\end{figure*}

In the dipole-feedback workflow, spatial electric and magnetic fields
drive TDDFT, and the induced molecular dipole supplies the FDTD current.
We obtained the structure-mediated return by subtracting the dipole's
electric field in vacuum from that in the nanostructure geometry. The
coupled run covered 20.32~fs. For fixed ions, the
electron-number density change
$\Delta n(\mathbf r,t)=n(\mathbf r,t)-n(\mathbf r,t_0)$ gives the total
dipole change $\Delta\mathbf p(t)=\mathbf p(t)-\mathbf p(t_0)
=-e\int\mathbf r\Delta n(\mathbf r,t)\,d^3r$, where $e$ is the elementary
charge and $t_0$ the initial electronic time. The peak $|\Delta p_x|$ is $1.64\times10^{-3}$~e~bohr, and
the largest returned electric-field component in the molecular patch is
$5.12\times10^{-9}$~a.u. (Fig.~\ref{fig:au-c2h2-nearfield}).
Increasing the FDTD grid from 103 to 129 points along $x$ changed both
maxima by less than 1\%. Supplementary Movie~S2
(\nolinkurl{near-field-dynamics.mp4}) shows the time evolution.

A separate three-step C$_2$H$_2$ test on a $40^3$ vacuum FDTD grid
examined iterated spatial coupling, including orbital-magnetic currents
and the Coulomb correction (Eqs.~\ref{eq:molecular-return-current} and
\ref{eq:molecular-self-field}). With
$\Delta t_e=0.003$ and $\Delta t_f=0.0003$~a.u., the polarization and
magnetization endpoints converged in two trials per interval. The residual of the balance among source work, EM-field work and Coulomb
self-energy was below $2.1\times10^{-20}$~Ha, and the magnetic-work
discrepancy below $3.0\times10^{-21}$~Ha. Relative to the largest
injected-source work over the three intervals, the balance residual was
about $2\times10^{-15}$ and the electronic-to-source work discrepancy
was about $6\times10^{-7}$ (absolute maximum $5.52\times10^{-12}$~Ha).
These residuals quantify the consistency of the coupled updates
(Section~\ref{sec:molecular-diagnostics}).

\subsection{External structure tools and thermal snapshots}
\label{sec:si-thermal-snapshots}

\begin{figure*}[!tp]
 \centering
 \includegraphics[width=0.57\textwidth]{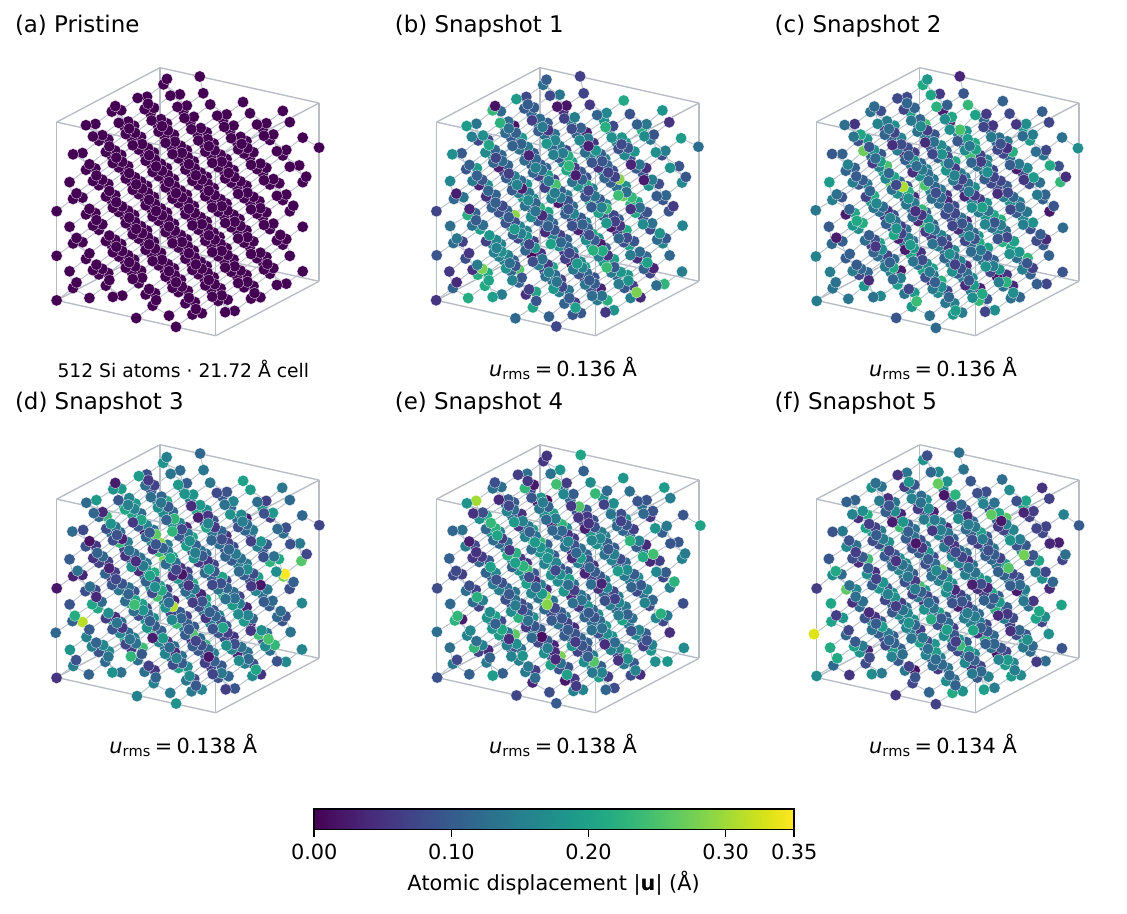}
 \caption{Si thermal snapshots obtained through the SALMONpy--phonopy
 workflow: (a) pristine 512-atom supercell and (b--f) five quantum harmonic
 configurations at 300~K, including zero-point motion. All panels show the
 full cell from the same viewpoint with displacements at their actual scale.
 Colors indicate displacement magnitudes $|\mathbf u|$ relative to (a).
 Cell edges are
 21.72~\AA. Bonds connect the same in-cell nearest-neighbor pairs in each
 panel. Snapshot seeds are 20261210--20261214 in panel order. The displayed
 $u_{\rm rms}$ is the root-mean-square magnitude of the three-dimensional
 displacement over all 512 atoms. The structures use Fourier-interpolated
 QE/PBE force constants from a $4\times4\times4$ $\mathbf{q}$ mesh.}
 \label{fig:si-thermal-snapshots}
\end{figure*}

For the thermal-disorder calculations, SALMONpy imported Si PBE force
constants computed with QE~7.6 on a $4\times4\times4$ $\mathbf{q}$ mesh
through phonopy (Section~\ref{sec:workflows}). Fourier interpolation
provided force constants for a 512-atom supercell (256 commensurate
$\mathbf{q}$ points, $4\times4\times4$ conventional cells, $a=5.43$~\AA).
Phonopy sampled five configurations at 300~K from 1533 nontranslational
harmonic modes, including zero-point motion (Fig.~\ref{fig:si-thermal-snapshots}).
The root-mean-square (RMS) displacements ranged from 0.134 to
0.138~\AA, close to the room-temperature three-dimensional
RMS displacement of 0.133~\AA\ inferred from the measured isotropic
Debye--Waller factor~\cite{Ogata2008Silicon}. The ASE-compatible structures
can be used for ground-state and TDDFT calculations.

\subsection{AI-assisted integration of an external solver}
\label{sec:assistant-planning}

\begin{figure*}[!tp]
 \centering
 \includegraphics[width=0.82\textwidth]{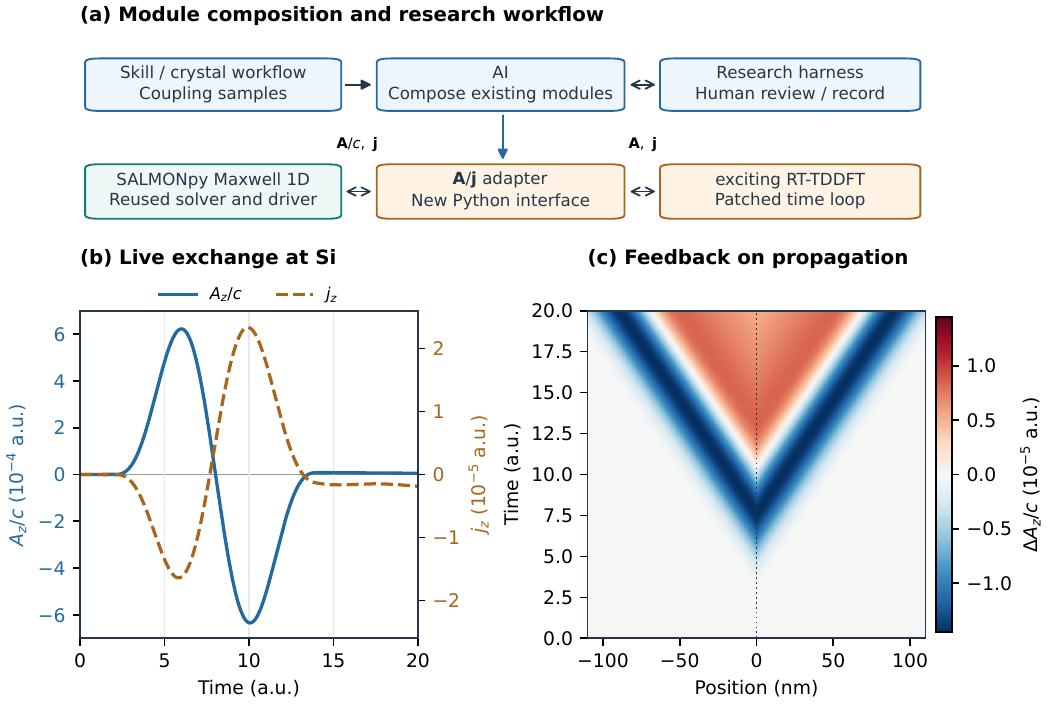}
 \caption{AI-assisted integration of exciting with SALMONpy. (a) Module
 composition guided by the Skill and workflow. The existing Maxwell solver
 and coupling driver exchange $\mathbf A/c$ and charge-current density
 $\mathbf j$ through a Python adapter to the patched exciting loop.
 (b) Recorded $A_z/c$ (solid blue) and charge-current density $j_z$
 (dashed orange) at the Si point.
 (c) $\Delta A_z/c=(A_z^{\rm Si}-A_z^{\rm vac})/c$, the difference between
 the live Si calculation and a vacuum control, centered at the material
 cell (dotted line). Propagation in both directions shows the influence of the returned current.}
 \label{fig:exciting-coupling}
\end{figure*}

To examine how an assistant can extend an existing light--matter
calculation, we coupled the all-electron code exciting
sodium~\cite{ExcitingSodiumRT} to SALMONpy through a Python subprocess
adapter and a localized patch to the exciting time loop
(Fig.~\ref{fig:exciting-coupling}). The crystal-response workflow and
coupling examples guided the assistant in reusing the
\texttt{Multiscale1D} Maxwell solver and the \texttt{couple} interface.
At each interval, the adapter converts
SALMONpy's $\mathbf A/c$ to exciting's vector potential and returns the
physical charge-current density normalized by the electronic unit-cell
volume. The harness linked the fixed inputs and audit records to researcher
confirmation and the completed run.

On Apple Silicon, the demonstration used a saved Si state ($8^3$
$\mathbf{k}$-point mesh), one material cell of width $6.852$~bohr and
512 vacuum cells on each side. A weak, $z$-polarized pulse propagated
along $x$ with amplitude $5\times10^{-4}$~a.u., carrier angular frequency
0.5~a.u. and duration 12~a.u. A single exciting worker with four
OpenMP threads completed 400 intervals at $\Delta t=0.05$~a.u. The peak $|j_z|$ was $2.33\times10^{-5}$~a.u.
Replaying the accepted current reproduced the Maxwell histories exactly. This verifies live
exchange and feedback for the tested single-point calculation.

By reusing EM-field propagation, boundary and source handling, time-loop
coordination and research records, the assistant confined new code to
the electronic adapter, external time-loop patch and code-specific tests.

\subsection{Researcher-guided laser excitation in bulk silicon}
\label{sec:si-ai-convergence}

\begin{table*}[!tp]
\centering
\small
\setlength{\tabcolsep}{4pt}
\renewcommand{\arraystretch}{1.1}
\caption{AI proposals, researcher decisions and supporting functions in
session E. HPC calculations are planned. GS denotes ground state and
RT denotes real time.}
\label{tab:si-ai-interaction}
\begin{tabular}{@{}>{\raggedright\arraybackslash}p{0.10\textwidth}>{\raggedright\arraybackslash}p{0.30\textwidth}>{\raggedright\arraybackslash}p{0.23\textwidth}>{\raggedright\arraybackslash}p{0.31\textwidth}@{}}
\hline
Stage & AI proposal and action & Researcher decision & Role of SALMONpy \\
\hline
Planning &
Choose observables and batch TDDFT with projections. Propose a low-cost pilot. &
Select the proposal from session E within the local budget. &
Hook delivers the Skill. The workflow orders the stages, and JSON tasks and examples guide solver and analysis selection. \\
Pilot &
Prepare $14^3/2^3$ GS and zero/strong-field 2~fs RT tests. Inspect output and cost. &
Approve the runs, adopt the GS, omit intermediate saves. &
Harness stores audited inputs, reviews, state inventory and run and adoption records. \\
Grid &
Compare $14^3$, $16^3$ and $18^3$. Recommend $18^3$. &
Adopt new GSs and select $16^3$. &
\texttt{plan\_grid\_scan} supports finite trials. Accepted GSs are reused for weak and strong fields. \\
Time step &
Compare 2, 1 and 0.5~as. Recommend 1~as. &
Select 2~as after comparison. &
Reuse GS and 2~as results. \texttt{analysis.spectrum} and comparison plots support review. \\
HPC plan &
Propose $\mathbf{k}$-point refinement followed by an empty-state scan. &
Request a larger-scale convergence plan. &
Convergence task and measured costs support rank and memory estimates. Session notes retain decisions. \\
\hline
\end{tabular}
\end{table*}

Five independent Codex sessions proposed calculations for ultrashort
laser excitation in bulk Si. Session A started from the SALMON
manual and samples~\cite{SALMON230}. Sessions B--E started from SALMONpy.
Their guidance progressed from API examples to workflows, the JSON
catalog, and a session Hook with a prepared research folder. All
proposed PZ-LDA RT-TDDFT and similar observables. The researcher
selected the proposal from session E for the local study
(\ref{app:ai-session-records}).

In session E, Hook guidance, JSON tasks, Si examples and solver source informed the discussion of observables and cost and the choice of the batch projection workflow. The harness linked run confirmations, GS adoptions, audited
inputs and saved states (Table~\ref{tab:si-ai-interaction}).
The pilot calculation verified the excitation output and measured its computational cost.

\begin{figure*}[!tbp]
\centering
\includegraphics[width=0.86\textwidth]{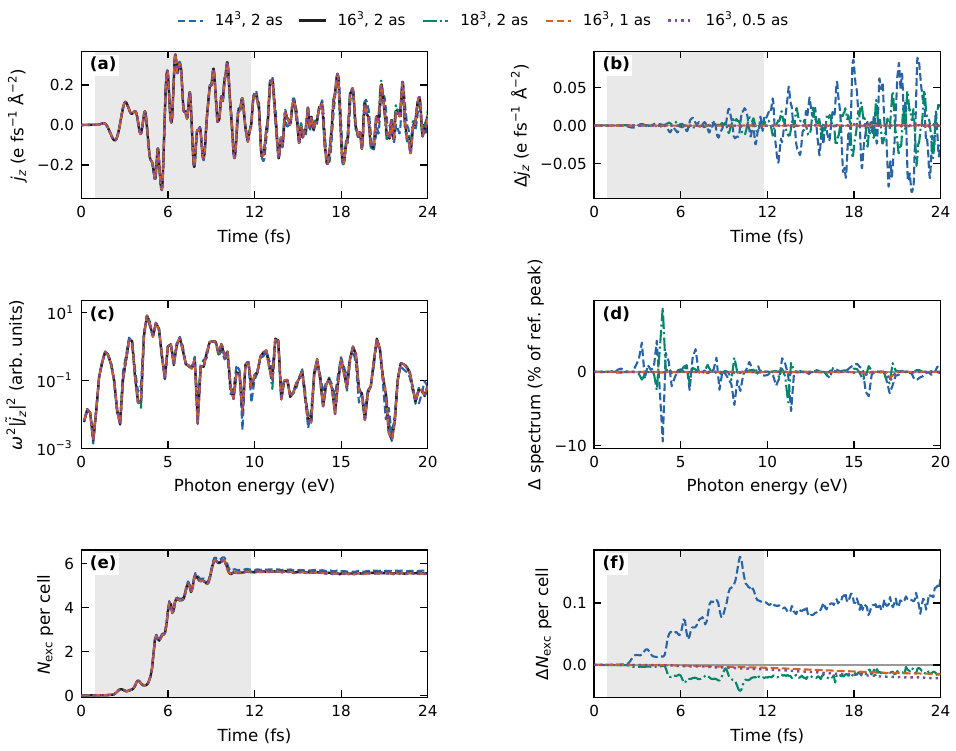}
\caption{Representative diagnostics from session E.
The strong-field responses at $10^{13}$~W/cm$^2$ compare grid and
time-step trials with a common reference ($16^3$, 2~as). The 1.55~eV
pulse has a support of 10.672~fs beginning at 1~fs (shaded). All trials
use a shifted full $2^3$ $\mathbf{k}$-point mesh and 32 states. (a) Current,
(c) current-derived spectrum $\omega^2|\widetilde{j}_z(\omega)|^2$
with a common 24~fs Hann window and scale, and (e) projected
excitation count per Si$_8$ cell from valence-band depletion. Panels (b),
(d) and (f) show signed
differences from the reference. Spectral differences are scaled by the
reference peak over the displayed band. Weak-field trials at
$10^{10}$~W/cm$^2$ were also reviewed.}
\label{fig:si-ai-convergence-review}
\end{figure*}

The assistant applied the same spectral processing to each trial
(Fig.~\ref{fig:si-ai-convergence-review}). At the stronger excitation,
refining the grid from $16^3$ to $18^3$ at 2~as yielded RMS differences
of 10.5\% for $j_z(t)$ and 7.05\% for the Hann-windowed spectrum over
0--20~eV, relative to the finer grid. At fixed electron number, we estimate
the total excitation count from the loss of population in the initially
occupied valence subspace. Its mean over 12--24~fs differed between the two grids by 0.27\% at the stronger excitation and about 12\% at the weaker excitation. Reducing the time
step from 2 to 1~as on the $16^3$ grid changed the strong-field current,
spectrum and mean excitation count by 0.26\%, 0.66\% and 0.18\%, respectively.

The required refinement thus depends on the target observable and the excitation regime. The assistant recommended $18^3$ and 1~as. After reviewing the comparisons
and computational costs, the researcher chose $16^3$ and 2~as (0.002~fs)
for the local study.

In the strong-field trials, the mean post-pulse population projected onto the included conduction states was about one electron per Si$_8$ cell below the valence depletion. The assistant proposed a separate
empty-state convergence test for the conduction-band analysis, along with $\mathbf{k}$-point trials whose cost was estimated from the local runs.

\FloatBarrier
\section{Conclusions}

SALMONpy combines classical electrodynamics with quantum material models
in regions where microscopic dynamics matter. The two applications
illustrate different uses of this approach. The multilayer cavity
couples a local HSE06 silicon response to propagation in a dispersive
structure. The gold--acetylene example couples spatially varying
electric and magnetic fields to molecular excitation and includes the
EM-field returned by the induced dipole.
Coupled simulations can resume on a different MPI layout. The connection
to exciting shows how an
external electronic solver can reuse the same EM-field propagation and
coupling machinery.

The same modularity supports AI-assisted research. In the bulk-Si
laser-excitation study, the current, spectrum and excitation count responded differently to
refinement, so the assistant's comparisons helped the researcher choose
working conditions for the intended observables. Recording these choices
alongside audited inputs and saved states makes the calculations easier
to review and provides a starting point for larger trials.

\appendix
\counterwithin{equation}{section}
\counterwithin{table}{section}
\renewcommand{\theequation}{\Alph{section}.\arabic{equation}}
\renewcommand{\thetable}{\Alph{section}.\arabic{table}}
\section{External coupling conventions}
\label{app:interface}

SALMONpy exchanges capability declarations, setup and EM-field responses
using JSON metadata and double-precision arrays. The optional spatial
grid-patch metadata distinguish point samples from cell averages and
specify each component's position and time offset. Staggered-time
solvers declare their interpolation to common sample times.

The profile uses the atomic/Gaussian conventions in
Table~\ref{tab:interface-contract}. Adapters convert $\mathbf A$ to the
native $\mathbf A/c$ and particle currents to physical charge-current
density.

\begin{table*}[!t]
\centering
\small
\caption{Physical conventions of the external LMC profile. Each adapter
declares the quantities and operations it supports.}
\label{tab:interface-contract}
\begin{tabular}{p{0.25\textwidth}p{0.66\textwidth}}
\hline
Item & Convention \\
\hline
EM-field units & $\mathbf E,\mathbf B,\mathbf H,\mathbf D$ in $e/a_0^2$
(Gaussian). $\mathbf A$ in $E_h/e$ and $\mathbf A/c$ in $\hbar/(ea_0)$. \\
Driving EM-field & Physical $\mathbf A$, $\mathbf E$, or $\mathbf B$,
as declared by the engine. \\
Periodic response & Cell-averaged charge-current density $\mathbf j$ in
$e/(a_0^2t_{\rm au})$. Polarization $\mathbf P$ or magnetization $\mathbf M$
in $e/a_0^2$. \\
Isolated response & Total dipole $\mathbf p$ in $ea_0$ or its time
derivative in $ea_0/t_{\rm au}$. The driver converts these to FDTD sources. \\
Spatial mapping & Stable point identifiers and positions. Representative
FDTD volume $V_i$ and electronic unit-cell volume $\Omega_{\rm el}$ are distinct. \\
Model compatibility & Declared gauge, EM-field scale, coordinate frame, and
ownership of induced EM-field contributions. \\
Numerical representation & Finite double-precision values with declared array
shapes and ordering. Unit and sign conversions are explicit. \\
\hline
\end{tabular}
\end{table*}

Adapters convert between the external $\mathbf B$ and native FDTD
$\mathbf H$ using $\mathbf B=\mathbf H+4\pi\mathbf M$. The two coincide in vacuum. Explicitly declaring which solver owns
induced EM-field contributions prevents double counting.

A material identifier (ID) selects catalog data. The \texttt{backend}/\texttt{model}
pair and adapter version identify the method, while the initial-state ID
and manifest digest identify the ground state. Point IDs distinguish
independently driven instances of the same model and initial state.
A run ID, ordered point-to-material map and input hashes preserve these
associations across outputs, checkpoints and MPI layouts.

Setup checks the time step, point map and EM-field compatibility before
supplying the initial drive and obtaining the initial endpoint current. The adapter declares any interpolation or prediction of the
drive. Each accepted step advances the points by one interval
$[t_\ell,t_{\ell+1}]$ with $t_\ell=t_0+\ell\Delta t$. Endpoint and interval-averaged
currents have distinct declared times. Because points can advance
independently, an unsuccessful advance
invalidates the connection. A checkpoint commits all material and EM-field states and required
histories at a common boundary, with hashes and a manifest preserving
the time origin for restart.

\section{Cost estimates for hybrid exchange}
\label{app:hybrid-estimate}

The hybrid workflow checks symmetry against the structure, occupations,
spin and driving EM-field before proposing an MPI layout compatible with
the GS and RT backends. For eligible inputs, the grids, occupied orbitals,
retained symmetry and MPI layout determine estimates of time per exchange evaluation, FFT count, logical communication volume and peak memory per rank for two FFT schemes, one over $\mathbf{k}$ points and the other over real-space orbital pairs. The audit honors supported explicit settings. When a choice is available, it recommends the faster scheme if the estimated times differ substantially. Otherwise, the researcher selects the scheme and the inputs are audited again. The solver checks eligibility at
initialization.

Cross-validation on 50 synthetic Si$_8$ exchange cases held out each pair
of spatial and $\mathbf{k}$ meshes in turn. The estimator deferred close
cases for review and recommended the scheme measured to be faster in all other cases. The tests used a fixed single-host MPI layout.

\section{Numerical tests for convergence trials}
\label{app:convergence-tests}

For grid refinement, let $j^{(c)}_\alpha(t_i)$ and $j^{(f)}_\alpha(t_i)$
denote the coarse and fine current traces at $N_t$ common times, with
$\alpha=x,y,z$. The RMS difference $D_j$ and the
fine-current RMS $j_f$ are
\begin{equation}
 \begin{aligned}
 D_j&=\left[\frac{1}{3N_t}\sum_{i,\alpha}
 \left(j^{(c)}_\alpha(t_i)-j^{(f)}_\alpha(t_i)\right)^2\right]^{1/2},
 \\
 j_f&=\left[\frac{1}{3N_t}\sum_{i,\alpha}
 \left(j^{(f)}_\alpha(t_i)\right)^2\right]^{1/2}.
 \end{aligned}
 \label{eq:current-rms}
\end{equation}
A pair passes the numerical screening criterion
$D_j\leq\varepsilon_{\mathrm{abs}}+\varepsilon_{\mathrm{rel}}j_f$
with absolute and relative tolerances and allowance for roundoff.
The report gives $D_j/j_f$ for $j_f>0$. Comparisons use common samples
on nested time grids and time steps
satisfying Eq.~\ref{eq:electron-number-tolerance}. Screening can stop at
the first passing pair of converged GSs and identify the coarser grid of that pair. A grid with no passing time step
remains unresolved. The researcher decides whether the resulting accuracy
is sufficient for the research objective or further trials are needed.

Next, the spatial grid is fixed and the time step is refined as
$\Delta t,\Delta t/2,\ldots$. The workflow checks the evolving electron number $N_e(t_i)$ against the
tolerance condition
\begin{equation}
 \max_i|N_e(t_i)-N_{\mathrm{ref}}|
 \leq\eta_{\mathrm{abs}}+\eta_{\mathrm{rel}}N_{\mathrm{ref}},
 \label{eq:electron-number-tolerance}
\end{equation}
where $N_{\mathrm{ref}}$ is the initial measured value or an explicitly supplied
electron count. The report identifies the largest tested step meeting this
criterion. When current tolerances are specified, adjacent time-step trials are
also compared component by component at common times:
\begin{equation}
 |j^{(\Delta t)}_\alpha(t_i)-j^{(\Delta t/2)}_\alpha(t_i)|
 \leq\delta_{\mathrm{abs}}+
 \delta_{\mathrm{rel}}|j^{(\Delta t/2)}_\alpha(t_i)|
 \quad\text{for all }i,\alpha.
 \label{eq:time-step-current-tolerance}
\end{equation}
The report uses Eqs.~\ref{eq:electron-number-tolerance} and~\ref{eq:time-step-current-tolerance}
separately to assess norm preservation and observable convergence.

\section{Numerical settings for the validation examples}
\label{app:benchmark-settings}

Table~\ref{tab:benchmark-settings} brings together the principal
discretizations and parallel layouts. Optical geometries and drives
are given with the respective examples in Section~\ref{sec:validation}.

\begin{table*}[!t]
\centering
\small
\setlength{\tabcolsep}{4pt}
\renewcommand{\arraystretch}{1.16}
\caption{Numerical conditions for the validation examples. Time steps
are in atomic units unless otherwise indicated. Grid sizes are point
counts along the three axes. A dash denotes an inapplicable or unlisted
setting.}
\label{tab:benchmark-settings}
\begin{tabular}{@{}>{\raggedright\arraybackslash}p{0.17\textwidth}
>{\raggedright\arraybackslash}p{0.23\textwidth}
>{\raggedright\arraybackslash}p{0.34\textwidth}
>{\raggedright\arraybackslash}p{0.20\textwidth}@{}}
\hline
Example & EM-field grid and step & Material grid, sampling and step & Parallel layout \\
\hline
Protected step retry
(Sec.~\ref{sec:hierarchical-mpi-validation}) &
One-dimensional Maxwell solver &
Two Libxc-PBE TDDFT groups, 32 coupled steps at $\Delta t=0.02$ &
One EM-field rank and two two-rank TDDFT groups \\
Repartitioned restart
(Sec.~\ref{sec:hierarchical-mpi-validation}) &
Nonuniform $48\times4\times4$ FDTD, $\Delta t_f=0.0025$ &
TiO$_2$ CP slab and Si HSE06 with learned ACE, electronic grid $8^3$,
shifted $2^3$ $\mathbf{k}$ mesh, two occupied states, $\Delta t_e=0.01$ &
One EM-field and one TDDFT rank
$\leftrightarrow$ two EM-field and four TDDFT ranks \\
Multilayer cavity
(Sec.~\ref{sec:si-cavity}) &
$1920\times4\times4$ FDTD with spacings $0.521$, $1.058$, and
$1.058$~nm along $x$, $y$, and $z$, respectively,
$\Delta t_f=0.0025$. PML at both $x$ boundaries and periodic along $y,z$. &
Si$_8$ HSE06 with learned ACE, $16^3$ electronic grid, $4^3$
$\mathbf{k}$ mesh before symmetry reduction, $\Delta t_e=0.08$,
10,336 electronic intervals &
Four FDTD and twelve TDDFT ranks \\
Au--C$_2$H$_2$
(Sec.~\ref{sec:gold-molecular-nearfield}) &
$129\times95\times95$, spacing 3--12~bohr,
$\Delta t_f=0.01$, $9^3$ transfer patch &
Four-pole Au LD and fixed-ion C$_2$H$_2$ PZ-LDA TDDFT,
electronic grid $24\times24\times32$, $\Delta t_e=0.04$,
21,000 electronic steps &
Fourteen FDTD and two TDDFT ranks \\
Spatial molecular feedback
(Sec.~\ref{sec:gold-molecular-nearfield}) &
$40^3$ vacuum FDTD, $\Delta t_f=0.0003$ &
C$_2$H$_2$ PZ-LDA, $\Delta t_e=0.003$, three electronic steps &
-- \\
Si thermal snapshots
(Sec.~\ref{sec:si-thermal-snapshots}) &
-- &
QE 7.6/PBE force constants on a $4^3$ $\mathbf{q}$ mesh,
512-atom phonopy supercell, 300~K &
-- \\
Live exciting exchange
(Sec.~\ref{sec:assistant-planning}) &
One material cell (6.852~bohr), 512 vacuum cells on either side,
$\Delta t=0.05$ &
exciting sodium, saved Si state on an $8^3$ $\mathbf{k}$ mesh,
400 coupled intervals &
One exciting process, four OpenMP threads \\
Si laser convergence
(Sec.~\ref{sec:si-ai-convergence}) &
Prescribed pulse &
PZ-LDA, $14^3$, $16^3$ and $18^3$ real-space grids, shifted $2^3$
$\mathbf{k}$ mesh, 32 states, time-step trials at 2, 1 and 0.5~as &
16 MPI ranks, one thread per rank \\
\hline
\end{tabular}
\par\smallskip
\parbox{\textwidth}{\raggedright In the multilayer cavity, the Si-site current $j_z$ is split equally in
volume-integrated weight between the two adjacent $z$-directed Yee
edges, whose dual volumes sum to 1.167~nm$^3$.}
\end{table*}

\section{Initial AI session records}
\label{app:ai-session-records}

The five Codex sessions used GPT-6.2 Sol with medium reasoning effort and
the same budget of 16 CPU threads and 32~GB of memory. Session A used
SALMON v2.3.0, and sessions B--E used SALMONpy revision \texttt{412b3593}.
Each initial guidance condition was sampled once. The assistants could
find additional documents, and their information sources overlapped
(Table~\ref{tab:si-ai-planning}). Sessions D and E used the
pseudopotential radius to estimate the grid spacing.

\begin{table*}[!tp]
\centering
\small
\setlength{\tabcolsep}{4pt}
\renewcommand{\arraystretch}{1.15}
\caption{Initial guidance, actual information sources and proposed starting
meshes in the five AI sessions. $N_r^3/N_k^3$ denotes the real-space
and $\mathbf{k}$ meshes. The lower panel summarizes initial proposal logs
for one session per condition. Commands count completed execution records
without wrapper events.}
\label{tab:si-ai-planning}
\begin{tabular}{@{}c >{\raggedright\arraybackslash}p{0.19\textwidth} >{\raggedright\arraybackslash}p{0.54\textwidth} >{\raggedright\arraybackslash}p{0.14\textwidth}@{}}
\hline
 & Initial guidance & Documents actually consulted & Initial $N_r^3/N_k^3$ \\
\hline
A & SALMON manual and samples &
\texttt{exercises.rst}, \texttt{input\_keyword\_list.rst},
bulk-Si exercises 04--06 and solver source &
$16^3/6^3$ \\
B & SALMONpy API and samples &
\texttt{API.md}, \texttt{examples/README.md}, \texttt{SI\_INTRO.md}, plus Skill and workflow guides discovered independently &
$24^3/4^3$ \\
C & B + Skill and workflows &
\texttt{SKILL.md}, workflow and validation references,
\texttt{CONVERGENCE.md}, task queries and Si samples &
$14^3/4^3$ \\
D & C + JSON task catalog &
Skill, workflow guides, \texttt{salmonpy.manual} and JSON tasks for
DFT, TDDFT, convergence and spectra, and the pseudopotential reader &
$14^3/4^3$ \\
E & D + session Hook and prepared research folder &
Hook-delivered Skill (v0.1.0a8), \texttt{workflow.md},
\texttt{salmonpy.manual} tasks \texttt{research\_crystal\_workflow},
\texttt{saved\_gs\_selection}, \texttt{dft}, \texttt{tddft},
\texttt{convergence}, \texttt{spectrum}, and Si exercises 04/06 &
$14^3/2^3$ \\
\hline
\end{tabular}
\par\medskip
\begin{tabular}{@{}lrrrrr@{}}
\hline
 & A & B & C & D & E \\
\hline
Uncached input ($10^3$ tokens) & 93 & 103 & 110 & 110 & 89 \\
Output ($10^3$ tokens) & 25 & 23 & 20 & 20 & 19 \\
Command records & 16 & 18 & 22 & 28 & 17 \\
\hline
\end{tabular}
\end{table*}

\FloatBarrier
\section*{CRediT authorship contribution statement}

\noindent\textbf{Tomohito Otobe}\quad Conceptualization (lead), Data curation,
Formal analysis, Funding acquisition, Investigation, Methodology, Project
administration, Resources, Software, Supervision, Validation, Visualization,
Writing -- original draft, Writing -- review and editing.

\noindent\textbf{Mizuki Tani}\quad Conceptualization (supporting),
Writing -- review and editing.

\noindent\textbf{Shunsuke Yamada}\quad Conceptualization (supporting),
Writing -- review and editing.

\noindent\textbf{Takeshi Iwasa}\quad Methodology (supporting, near-field theory),
Writing -- review and editing.

\section*{Acknowledgements}

This work was supported by the MEXT Quantum Leap Flagship Program
(MEXT Q-LEAP), Grant No. JPMXS0118067246; JSPS KAKENHI, Grant
No. 24K23024; and the MEXT Next-Generation Computational Science
Global Reach \& Innovation Program (GRIP), Japan Grant Number
JPMXP1920260201. This work used computational resources of the
supercomputer Fugaku provided by the RIKEN Center for Computational Science
(Project ID: hp260497).

\section*{Software and data availability}
SALMONpy \texttt{0.1.0a8} is publicly available on GitHub (Program summary).
We built and installed a wheel from the public commit on Apple Silicon
macOS with Python 3.14. Wheel CI for Python 3.10--3.14 passed on
Linux, macOS and Windows for the same commit.
\ref{app:benchmark-settings} lists calculation settings and
\ref{app:ai-session-records} records the software revisions used in the
AI-session study. The text cites external reference data. The accession
for calculation inputs, benchmark outputs and figure scripts will be
supplied at deposition.

\section*{Declaration of generative AI and AI-assisted technologies in the manuscript preparation process}
During manuscript preparation, Tomohito Otobe used \mbox{OpenAI Codex} to assist
with drafting and editing, and \mbox{Anthropic Claude} to review the manuscript
and suggest revisions to the text. He reviewed and revised the resulting
text. The authors are responsible for the published article.

\bibliographystyle{elsarticle-num}
\bibliography{references}
\end{document}